\documentclass{aa}  
\usepackage[table]{xcolor}

\providecommand{\noopsort}[1]{}
\usepackage{graphicx}
\usepackage{txfonts}
\usepackage[colorlinks=True,linkcolor=blue,citecolor=blue]{hyperref}
\usepackage{url}
\usepackage{mathtools}
 \usepackage{booktabs}
\usepackage{multirow}
 \usepackage{placeins}  
\usepackage{orcidlink}

\usepackage{siunitx}
\usepackage{etoolbox}
\makeatletter
\patchcmd{\appendix}{\clearpage}{}{}{}
\makeatother
\begin{document} 

   \title{Starburst in Pieces at High Redshift: A Sub-kpc View of Stars, Dust, Ionized, and Molecular Gas in GN20}
\author{M. Hamed\inst{1}\orcidlink{0000-0001-9626-9642}
\and L. Colina\inst{1}\orcidlink{0000-0002-9090-4227}
\and P. G. P\'erez-Gonz\'alez\inst{1}\orcidlink{0000-0003-4528-5639}
\and J. \'Alvarez-M\'arquez\inst{1}\orcidlink{0000-0002-7093-1877}
\and L.\,A. Boogaard\inst{3}\orcidlink{0000-0002-3952-8588}
\and H. \"Ubler\inst{4}\orcidlink{0000-0003-4891-0794}
\and A. Bik\inst{5}\orcidlink{0000-0001-8068-0891}
\and A. Crespo G\'omez\inst{2}\orcidlink{0000-0003-2119-277X}
\and G. Venturi\inst{8}\orcidlink{0000-0001-8349-3055}
\and A. Wei\ss\inst{6}\orcidlink{0000-0003-4678-3939}
\and S. Arribas\inst{1}\orcidlink{0000-0001-7997-1640}
\and A.\,J. Bunker\inst{7}\orcidlink{0000-0002-8651-9879}
\and L. Costantin\inst{1}\orcidlink{0000-0001-6820-0015}
\and G. Cresci\inst{8}\orcidlink{0000-0002-5281-1417}
\and S. Gillman\inst{9,10}\orcidlink{0000-0001-9885-4589}
\and J.\,A. Hodge\inst{3}\orcidlink{0000-0001-6586-8845}
\and G.\,C. Jones\inst{11,12}\orcidlink{0000-0002-0267-9024}
\and N. Kumari\inst{13}\orcidlink{0000-0002-5320-2568}
\and I. Lamperti\inst{1}\orcidlink{0000-0003-3336-5498}
\and C.-L. Liao\inst{3}\orcidlink{0000-0002-5247-6639}
\and G. \"Ostlin\inst{5}\orcidlink{0000-0002-3005-1349}
\and M. Perna\inst{1}\orcidlink{0000-0002-0362-5941}
\and P. Rinaldi\inst{14}\orcidlink{0000-0002-5104-8245}
\and L. Ulivi\inst{1}\orcidlink{0009-0001-3291-5382}
\and P. van der Werf\inst{3}\orcidlink{0000-0001-5434-5942}
}

\institute{Centro de Astrobiolog\'ia (CAB), CSIC-INTA, Ctra. de Ajalvir km 4, Torrej\'on de Ardoz, E-28850, Madrid, Spain
\and
Space Telescope Science Institute (STScI), 3700 San Martin Drive, Baltimore, MD 21218, USA
\and
Leiden Observatory, Leiden University, PO Box 9513, NL-2300 RA Leiden, The Netherlands
\and
Max-Planck-Institut f\"ur extraterrestrische Physik, Gie{\ss}enbachstra{\ss}e 1, D-85748 Garching, Germany
\and
Department of Astronomy, Oscar Klein Centre, Stockholm University, AlbaNova University Centre, Stockholm, 106 91, Sweden
\and
Max-Planck-Institut f\"ur Radioastronomie, Auf dem H\"ugel 69, D-53121 Bonn, Germany
\and
Department of Physics, University of Oxford, Denys Wilkinson Building, Keble Road, Oxford OX1 3RH, UK
\and
INAF -- Osservatorio Astrofisico di Arcetri, Largo E. Fermi 5, I-50125 Firenze, Italy
\and
Cosmic Dawn Center (DAWN), Denmark
\and
DTU Space, Technical University of Denmark, Elektrovej, Building 328, 2800 Kgs. Lyngby, Denmark
\and
Kavli Institute for Cosmology, University of Cambridge, Madingley Road, Cambridge CB3 0HA, UK
\and
Cavendish Laboratory, University of Cambridge, 19 JJ Thomson Avenue, Cambridge CB3 0HE, UK
\and
AURA for European Space Agency (ESA), ESA Office, Space Telescope Science Institute, 3700 San Martin Drive, Baltimore, MD 21218, USA
\and
Department of Astronomy, The University of Texas at Austin, Austin, TX 78712, USA
}


   \date{}

\abstract
{The dusty, infrared-luminous phase hosts the most intense star formation in galaxies and is a key stage in the growth of massive galaxies. How it proceeds inside a galaxy remains poorly known, because before JWST the stellar emission of dusty star-forming galaxies could not be resolved together with their cold gas and dust, blending the view of their star formation and of their obscured active nuclei (AGN).}
{GN20 at $z=4.055$ is one of the brightest ($S_{850\,\mu\mathrm{m}}\approx20$~mJy, $L_{\rm IR}\approx1.5\times10^{13}\,L_\odot$) and most extended ($\approx14$~kpc along its major axis in gas and dust) unlensed submillimeter galaxies known. We use resolved spectral energy distribution (SED) modeling to map its stellar mass, star formation, dust, and gas to establish how they are connected to each other and to the feeding of its obscured AGN.}
{We combine optical (HST/ACS), near-infrared (JWST/NIRCam), and mid-infrared (JWST/MIRI) imaging, near-infrared integral-field spectroscopy (JWST/NIRSpec), and (sub)millimeter continuum imaging (PdBI, NOEMA) at a common resolution of $0.28\arcsec$ (2~kpc). We fit each pixel, and the photometry integrated over the same area, with the same \texttt{CIGALE} grid. We build the first spatially resolved H$\alpha$/Pa$\alpha$ decrement of a DSFG at $z>4$ from NIRSpec and MIRI/MRS integral-field spectroscopy, and use the VLA CO(2--1) map to derive the resolved Kennicutt--Schmidt relation and depletion times.}
{The young stars that dominate the rest-frame ultraviolet light are not co-spatial with the bulk of the stellar mass, the dust, and the gas. The core and the bar, behind an average stellar $A_V\simeq4$~mag, hold 31\% of the stellar mass and half of the star formation of the last 10~Myr in 8\% of the area. The disc holds 63\% of the mass and 44\% of the star formation, while a young arm ($A_V\simeq1.1$~mag) emits more than half of the rest-frame ultraviolet light with only 6\% of the mass. Integrated fits underestimate the stellar mass by a factor of two, because the arm and the outer disc ($A_V\simeq2.3$~mag) outshine the old, obscured core and bar. The nebular attenuation from H$\alpha$/Pa$\alpha$ is $A_V=3.4\pm0.1$~mag where both lines are detected (1.8--5.0~mag), and the stellar-to-nebular color excess ratio is $0.68\pm0.03$.}
{GN20 is caught assembling the compact core of a massive, soon-to-be quiescent galaxy. Its extreme star formation (${\rm SFR}\approx2000\,M_\odot\,{\rm yr}^{-1}$ over the last 10~Myr, $\approx420\,M_\odot\,{\rm yr}^{-1}$ over 100~Myr) is driven from within a disc, by a bar. Underestimated stellar masses and star formation hidden even in Pa$\alpha$ may also affect other DSFGs, whose starburst classification often rests on integrated rest-frame optical masses.}
\maketitle
%
\section{Introduction}\label{sec:intro}

The internal structure of massive galaxies at high redshift holds direct information about how stellar mass assembles \citep{perez2013, Tacchella2015, Nelson2016, pg2023}, how dust is distributed relative to star formation \citep{Wuyts2012, Matharu2023, Hamed23a, Hamed23b, Hamed2026outshining}, and where supermassive black holes grow within their hosts \citep{Ferrarese2000, Schawinski2011, Kormendy2013}. At $z \sim 2$--4, dusty star-forming galaxies (DSFGs) account for a large share of the total cosmic star formation rate density \citep{PG2005, Magnelli2013, Zavala2021}, yet much of this activity is hidden behind heavy dust obscuration that suppresses rest-frame ultraviolet (UV) and optical emission \citep{Casey2014, Gruppioni2020, Barrufet2023}. Where star formation takes place within these galaxies, and how it relates to the growth of their central black holes, remained poorly known, particularly at $z \geq 4$ where angular resolution and sensitivity have historically been limiting factors \citep{Casey2014,Dunlop2017, Hodge2020}. These quantities are central to understanding how DSFGs evolve into the compact quiescent galaxies observed at $z \sim 1$--2 \citep{Hopkins2008, Toft2014}, a transition that may be driven by AGN feedback, gas exhaustion, or merger-driven redistribution of gas and stars, each of which leaves distinct spatial signatures in the stellar populations and dust distribution. Recent JWST results point to compaction, the growth of a dense core through gas inflow and a central starburst, as the dominant route to massive quiescent galaxies at $z>2$ \citep[e.g.][]{Chen2026}, and resolved observations of individual DSFGs are needed to see this process in action.\\

Integrated spectral energy distribution (SED) fitting has been the standard tool for deriving physical properties of high-redshift galaxies \citep[see][for a review]{Conroy2013}, with codes such as \texttt{MAGPHYS} \citep{daCunha2008}, \texttt{CIGALE} \citep{Boquien2019} and \texttt{Prospector} \citep{Leja2018}. By fitting broadband photometry or spectrophotometry \citep[e.g.,][]{Burgarella2025, Humire2025} to stellar population synthesis models combined with dust attenuation and emission prescriptions, it is possible to estimate stellar masses, star formation rates (SFRs), dust properties, and active galactic nuclei (AGN) contributions \citep[e.g.,][]{Ciesla2015, Leja2018, Boquien2019}. Applied to DSFGs, these methods have established their high stellar masses, while infrared (IR) and submillimeter observations have revealed their extreme IR luminosities and substantial dust reservoirs \citep{Daddi2009, Tan2014, Dudzeviciute2020, Hamed21}. However, integrated SED fitting treats galaxies as single unresolved sources. This assumption breaks down for complex systems with internal gradients in stellar age, dust obscuration, or the presence of confined AGN, all of which are expected in the most massive and actively star-forming galaxies.\\

Spatially resolved SED fitting, or two-dimensional (2D) SED, overcomes these limitations by applying the fitting procedure independently to each spatial element of galaxies. At low and intermediate redshifts, 2D SEDs have been used to map stellar mass, SFR, and dust attenuation across galaxies \citep{Lanyon-Foster2007, Zibetti2009, Wuyts2012, Wuyts2013, Sorba2015, Sorba2018, Abdurrouf2022}. Extending these techniques beyond $z \sim 1$ required the angular resolution and IR sensitivity of the James Webb Space Telescope (JWST). With NIRCam sampling the rest-frame UV and optical stellar continuum, MIRI probing rest-frame NIR wavelengths where the stellar emission is less sensitive to recent star formation and dust attenuation and where the emission of AGN-heated torus dust begins, peaking in the mid-infrared, and NIRSpec IFU providing spatially resolved spectrophotometry, resolved SED fitting of individual galaxies is now feasible from cosmic noon, where it has been combined with ALMA over the full set of HUDF filters \citep{Liao2026}, out to $z \sim 4$--9 \citep{Arteaga2023, arteaga2024, pg2023, Lines2025, Haryana2025, Hamed2026outshining}. These studies have also demonstrated that integrated SED fitting can systematically underestimate stellar masses due to outshining, where luminous young stellar populations mask the contribution of older, more massive stars to the broadband SED \citep{Sorba2018, Arteaga2023, arteaga2024, Hamed2026outshining}. In dusty star-forming galaxies a related bias arises from the obscuration itself. When most of the stars, young and old, lie behind very high dust columns, the integrated light is dominated by the few weakly obscured regions, and a fit to it misses the mass of the obscured ones \citep{Li2026, Boogaard2026bar}.

Among high-redshift DSFGs, GN20 ($z=4.055$; \citealt{Pope2005, Daddi2009}) in GOODS-North \citep{Giavalisco2004} has one of the most complete set of resolved observations. CO(2--1) imaging revealed a large rotating molecular disc with a dynamical mass of $\sim5\times10^{11}\,M_\odot$ \citep{Carilli2010, Hodge2013}, from which \citet{Hodge2015} measured the first resolved Kennicutt--Schmidt relation in a $z>4$ galaxy. MIRI imaging revealed the obscured stellar host, a compact nucleus coincident with the dust and CO peaks and undetected in the rest-frame ultraviolet \citep{Colina2023}. NIRCam imaging resolved the UV-bright clumps and placed GN20 in an overdensity of companions \citep{Crespo-Gomez2024}. NIRSpec IFU spectroscopy revealed a rotating H$\alpha$ disc with distributed star-forming clumps and, in the nucleus, broad emission in the H$\alpha$+[\ion{N}{ii}] complex, interpreted as either an outflow or emission from the broad-line region of an AGN; the WHAN diagnostic further indicates that the ionized gas is mostly ionized by the AGN \citep{Ubler2024}, and MIRI/MRS Pa$\alpha$ spectroscopy showed that these clumps avoid the nucleus and that most of the star formation emits no detectable recombination line \citep{Bik2024}. NOEMA imaging mapped the cold dust \citep{Boogaard2026} and, combined with MIRI, revealed a $\sim$3~kpc stellar and gas bar \citep{Boogaard2026bar}. GN20 therefore hosts, within a single galaxy, a gas-rich disc, a bar, off-nuclear clumps, a buried starburst and an AGN in a dense environment, and is the ideal target to study this phase in detail. 

\citet{Hamed26GN20AGN} performed SED decomposition on two apertures, a nuclear core ($r = 0.14\arcsec$, $\sim$1~kpc) and the full galaxy ($r = 1.4\arcsec$, 9.9~kpc), and found that the nucleus harbors a buried AGN whose contribution to the IR luminosity drops by a factor of $\sim$5 between the nuclear and integrated apertures due to dilution by the surrounding star formation, in agreement with the hints provided by the broad (~1000-2000 km/s) H$\alpha$ emission \citep{Ubler2024}. The two apertures also reveal steep gradients in dust attenuation, stellar mass concentration, and SFR surface density between the nuclear and galaxy-wide scales. These results demonstrate that critical physical components are missed in traditional integrated SEDs, yet two apertures sample only two points along what is a continuous distribution of physical properties across this spatially complex system. A full 2D SED analysis is needed to further quantify the effect of outshining, which has been shown to lead to stellar masses underestimated by up to $\sim$0.5--1~dex in high-redshift galaxies \citep{Sorba2018, Arteaga2023, arteaga2024, Hamed2026outshining}, constrain the spatial extent of the AGN contribution to the IR energy budget, and test whether the off-nuclear structures identified in NIRCam imaging \citep{Boogaard2026, Crespo-Gomez2024} represent genuinely young stellar complexes or older populations seen through variable dust columns.\\

The molecular gas provides the other half of the picture. GN20 is one of the few $z>4$ galaxies with sub-kpc CO imaging \citep{Hodge2013}. \citet{Hodge2015} combined its CO(2--1) emission with resolved 880~$\mu$m imaging to measure the Kennicutt--Schmidt relation within the galaxy at $\sim$1.7~kpc sampling, placing GN20 on the sequence of starbursts. Resolved star-formation laws are now measured at tens to few hundreds~pc in local AGN hosts and luminous infrared galaxies \citep{Casasola2015, PereiraSantaella2016, SanchezGarcia2022}, where the slope in the SFR and gas mass plane steepens and the depletion time shortens from the discs to the central kpc. At high redshift, resolved relations based on CO have since been measured in lensed and unlensed submillimeter galaxies at $z\sim2$--4.3 \citep{Chen2017, Sharda2018, Sharda2019, Westoby2026}, and from dust or [C\,\textsc{ii}] at $z\sim4.4$--4.5 \citep{Tsukui2023, Bethermin2023}. They find depletion times of $\sim$100~Myr, shorter in the centers, and kpc-scale star formation consistent with turbulence-regulated models \citep{Westoby2026}. The question for high-redshift starbursts is whether their order-of-magnitude higher efficiency is a global property or is confined to a compact region fed by inflow. A resolved SFR map independent of the dust continuum, combined with the existing CO map, allows this to be tested directly, and the recently identified stellar bar of GN20 \citep{Boogaard2026bar} makes it a natural laboratory for bar-driven inflow at $z=4$.\\

The same dataset also constrains the dust attenuation independent of the SED fitting. Resolved SED fitting measures the attenuation of the stellar continuum, but the column toward the ionized gas is generally higher, since the youngest, line-emitting stars remain embedded in their dusty birth clouds \citep{Calzetti2000}. The ratio between the two depends on the dust geometry and is therefore averaged away in the integrated spectra from which it is usually measured. Most such measurements rest on the Balmer decrement, which in dusty galaxies traces only the least obscured star-forming regions. Paschen lines, which are less attenuated than H$\alpha$, recover star formation invisible to the Balmer lines and to the optical continuum in local LIRGs \citep{GimenezArteaga2022}, are less biased by the dust covering fraction at $z\sim2$ \citep{FRESCO2026, Reddy2026}, and give nebular attenuations in the cores of dusty galaxies out to $z\sim7$ \citep{javier23, Arribas2024}. In GN20, the combination of NIRSpec/IFU H$\alpha$ \citep{Ubler2024} and MIRI/MRS Pa$\alpha$ \citep{Bik2024} makes a spatially resolved H$\alpha$/Pa$\alpha$ decrement possible for the first time in a DSFG at $z>4$, yielding both a map of the attenuation toward the star-forming gas and an external test of the attenuation recovered by the resolved fitting.\\

The paper is structured as follows. Section~\ref{sec:data} describes the observations. Section~\ref{sec:resolved_SED} presents the resolved SED fitting. Section~\ref{sec:results} presents the resolved properties (Sect.~\ref{sec:SED_fit_results}), the outshining bias (Sect.~\ref{sec:outshining}), the nebular attenuation and its comparison with the stellar one (Sects.~\ref{sec:nebular_av} and \ref{sec:neb_vs_stellar}) and the resolved star-formation law (Sect.~\ref{sec:tdep}). Section~\ref{sec:results} places GN20 in the context of galaxy evolution and Sect.~\ref{sec:conclusions} summarizes. We adopt a flat $\Lambda$CDM cosmology with $\Omega_m = 0.315$ and $H_0 = 67.4$ km s$^{-1}$ Mpc$^{-1}$ \citep{Planck2020}. At the redshift of GN20, this corresponds to a physical scale of $\sim7$ kpc per arcsecond. All stellar masses and SFRs assume a \citet{Chabrier2003} initial mass function (IMF) and a stellar population synthesis of \citet{BC03}.

\section{Observations and data}\label{sec:data}

The dataset combines the JWST, HST, and NOEMA millimeter observations of GN20 presented in \citet{Hamed26GN20AGN}, which we summarize here. GN20 was observed with JWST as part of program ID 1264 (PI: L.~Colina). The NIRCam imaging in F115W, F150W, F200W, F277W, F356W, and F444W samples the rest-frame ultraviolet and optical ($0.2$--$1\,\mu$m), and the MIRI imaging in F560W and F770W samples the rest-frame near-infrared ($1.1$--$1.5\,\mu$m); both were reduced as described in \citet{Crespo-Gomez2024} and \citet{Boogaard2026}. The resolved analysis is carried out at the angular resolution of F770W (Section~\ref{sec:data_prep}), and the longer-wavelength MIRI bands, with ${\rm FWHM}\geq0.42\arcsec$, are therefore not included in it. The NIRSpec IFU PRISM cube covers $0.6$--$5.3\,\mu$m (rest-frame $0.12$--$1.05\,\mu$m) at $R\sim30$--300 with $0.1\arcsec$ sampling \citep{Hamed26GN20AGN}. We complement the JWST data with archival HST/ACS imaging in F435W, F606W, F775W, and F814W \citep{Hodge2015}, and with the NOEMA 1.1~mm \citep[rest-frame 220\,$\mu$m;][]{Boogaard2026} and PdBI 880\,$\mu$m \citep{Carilli2010, Hodge2015} continuum maps, which sample the Rayleigh--Jeans tail of the dust emission. The MIRI F1280W and F1800W images (PSF FWHM $\approx0.41\arcsec$ and $0.59\arcsec$) cannot be matched to the common resolution and enter the per-pixel and region fits only as upper limits equal to the total flux of the galaxy, while the \textit{Spitzer} and \textit{Herschel} photometry, whose angular resolution does not allow extraction on sub-kpc scales, is not used there. All these bands enter the fit to the $r=1.4\arcsec$ aperture (Section~\ref{sec:resolved_SED}).

The ionized and molecular gas are traced by three additional maps, used as independent tracers against which the resolved stellar and dust properties are compared. The H$\alpha$ emission is measured from the G395H/F290LP NIRSpec IFU cube of \citet{Ubler2024} (PID 1264; $R\sim2000$--3500, pipeline 1.11.1, $0.05\arcsec$ pixels, PSF FWHM $\approx0.12\arcsec$), which resolves the narrow emission of the star-forming gas from the broad component associated with the active nucleus. The Pa$\alpha$ emission, observed at $9.48\,\mu$m, is taken from the MIRI/MRS line map of \citet{Bik2024} (pipeline 1.16.1, $0.17\arcsec$ pixels, PSF FWHM $\approx0.37\arcsec$); at rest-frame $1.876\,\mu$m it is considerably less affected by dust than H$\alpha$ and traces star formation in more heavily obscured regions. Both are tied to Gaia DR3 through the F560W and HST/WFC3 F105W imaging to $\approx$70 mas \citep{Ubler2024, Bik2024}. Together, the two lines provide the recombination-line decrement used to derive the nebular attenuation (Section~\ref{sec:nebular_av}). The molecular gas is traced by the VLA CO(2--1) integrated-intensity (moment-0) map of \citet{Hodge2013}, with a synthesized beam of $0.19\arcsec\times0.17\arcsec$ and $0.03\arcsec$ pixels, as in \citet{Hodge2015}, which we use to derive the resolved star-formation relation and the star-formation efficiency. The map integrates to 1.6~Jy~km~s$^{-1}$, 1.6 times the flux of the Gaussian fit to the integrated spectrum \citep{Hodge2013}. It was built from the cube after masking, in each channel, the pixels without significant emission \citep{Hodge2013}, which may bias its total flux high. Gas masses and depletion times derived from the flux measured form the Gaussian fit to the integrated spectrum would be 0.2~dex lower, while the slope of the relation would not change.

\begin{figure*}[]
\centering
\includegraphics[width=1\textwidth]{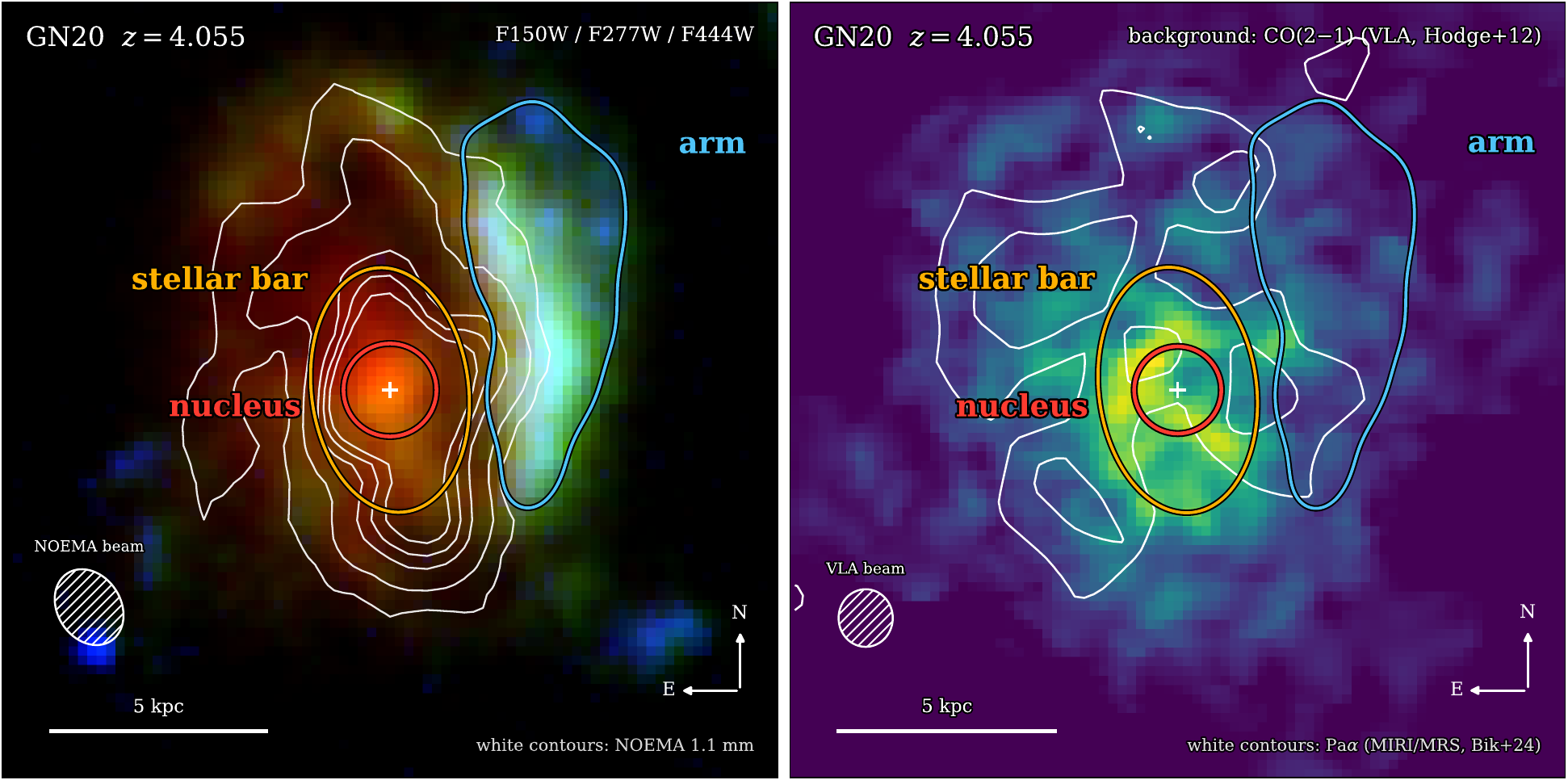}
\caption{Stellar, dust, and gas structure of GN20. Both panels show the same $2.5\arcsec \times 2.5\arcsec$ field, centered on the brightest F770W pixel (white cross). \textit{Left:} JWST/NIRCam color composite (F150W in blue, F277W in green, F444W in red; rest-frame 0.30, 0.55, and 0.88~$\mu$m) with the NOEMA 1.1~mm continuum (rest-frame 220~$\mu$m; \citealt{Boogaard2026}) overlaid as white contours at 5, 15, 30, and 40 $\sigma$. The NOEMA synthesized beam ($0.26\arcsec \times 0.20\arcsec$, PA~$=-33^\circ$) is shown in bottom left. \textit{Right:} VLA CO(2--1) integrated intensity \citep{Hodge2013} with the MIRI/MRS Pa$\alpha$ emission \citep{Bik2024} overlaid as white contours at 2, 3, and 4$\sigma$. The VLA synthesized beam ($0.19\arcsec \times 0.17\arcsec$) is shown in bottom left. The three regions used throughout this work are outlined in both panels: the nucleus (red; $r \sim 0.14\arcsec$, the same nuclear aperture of \citealt{Hamed26GN20AGN}), the stellar bar (orange; the F560W isophotal ellipse of \citealt{Boogaard2026bar}), and the UV-bright arm (blue; the largest connected region detected at $\geq 3\sigma$ in F150W). The scale bar corresponds to 5~kpc.}
\label{Fig:GN20_RGB}
\end{figure*}

\subsection{Data preparation for resolved SED fitting}\label{sec:data_prep}
All data used for the SED fitting were brought to a common astrometric frame and angular resolution following \citet{Hamed26GN20AGN}. In brief, the NIRSpec PRISM cube, which exhibits a systematic offset of $\sim-0.21\arcsec$ in RA and $\sim0.09\arcsec$ in Dec relative to the imaging, was aligned to the NIRCam F444W image by matching the continuum peak of the nuclear region, and all imaging and spectroscopic data were PSF-matched to the MIRI F770W resolution (${\rm FWHM}\approx0.28\arcsec$, 2~kpc at $z=4.055$), using the wavelength-dependent PSF model of \citet{DEugenio2024} for the NIRSpec cube and circular Gaussian kernels for the NOEMA and PdBI maps. More recent calibration-star measurements give a broader NIRSpec PSF (FWHM $\approx0.16$--$0.22\arcsec$), in agreement with STPSF \citep{Jones2026}. We use the \citet{DEugenio2024} relation, because the PSF matters only through the convolution kernel to the much coarser common resolution. Repeating the H$\alpha$ analysis with a $0.19\arcsec$ PSF changes the nebular $A_V$ by at most 0.01~mag and leaves $f_\star$ unchanged. Continuum and line emission in the NIRSpec cube were separated by masking channels within $\pm15$~nm of identified emission lines, and the continuum-only slices were adaptively binned into 42 pseudo-continuum points per pixel (median width 0.10~$\mu$m, target ${\rm S/N}=10$). Pixel uncertainties are derived from the original, non-PSF-matched images with the empty-aperture method \citep{Hamed2026outshining}.

\begin{figure*}[]
\centering
\includegraphics[width=1\textwidth]{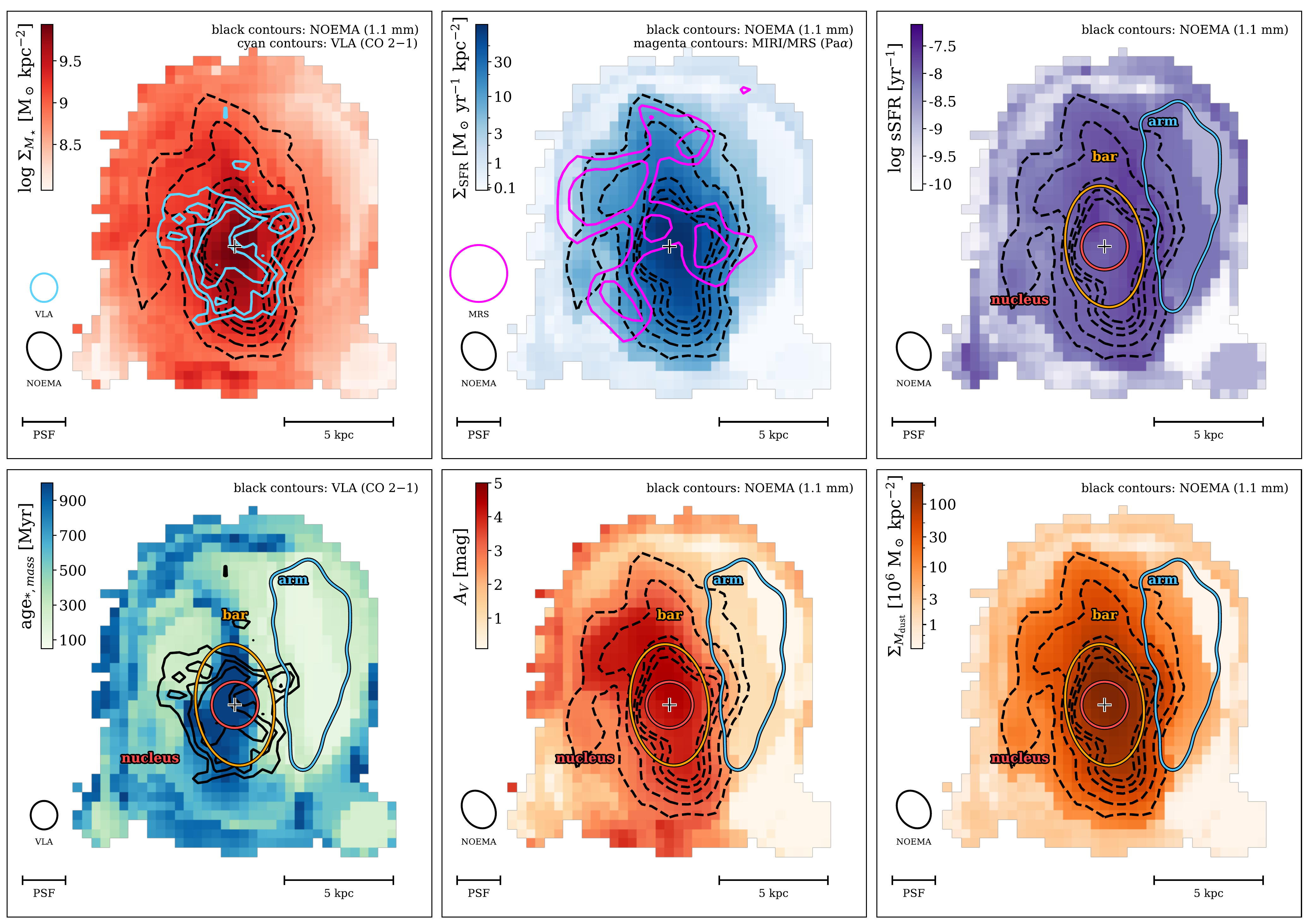}
\caption{Spatially resolved physical properties of GN20 from the per-pixel \textsc{cigale} fits (0.06$\arcsec$ pixels; 1016 pixels with at least five photometric bands detected at $\geq3\sigma$; pixels failing this criterion are left blank). \textit{Top row:} stellar-mass surface density $\Sigma_{M_\star}$, star-formation-rate surface density $\Sigma_{\rm SFR}$ averaged over the last 10~Myr, and specific star-formation rate sSFR. \textit{Bottom row:} mass-weighted stellar age, $V$-band attenuation of the stellar continuum $A_V$, and dust-mass surface density $\Sigma_{M_{\rm dust}}$. Dashed black contours show the NOEMA 1.1~mm continuum at 5, 15, 30, 40 and 50$\sigma$; solid contours show the VLA CO(2--1) line-integrated emission at 31, 46.5 and 62~mJy\,beam$^{-1}$\,km\,s$^{-1}$ (cyan in the stellar-mass panel, black in the age panel; levels as in \citealt{Hodge2013}) and the MIRI/MRS Pa$\alpha$ emission at 2, 3 and 4$\sigma$ (magenta; \citealt{Bik2024}). The colored outlines mark the regions analyzed in Sect.~\ref{sec:results}: the nucleus ($r=0.14\arcsec$, red), the stellar bar (ellipse of \citealt{Boogaard2026bar}, orange) and the UV-bright arm (blue); everything else is referred to as the obscured disc. The outermost one to two pixels of the maps (about 200 pixels) have 5--10 detected bands and no millimeter detection, so their dust mass and attenuation are set by the upper limits; the apparent outer ring in these maps is therefore not a physical structure. The synthesized beams of the contour data are drawn in the lower-left corner of each panel, together with the F770W PSF FWHM (0.28$\arcsec$) to which all images were matched, and a 5~kpc scale bar. }\label{fig:2D_properties}
\end{figure*}

All images and the PRISM cube used in the SED fits are on a common grid of $0.06\arcsec$ pixels (0.42~kpc), the pixel scale of the HST, NIRCam, and MIRI mosaics; the NIRSpec, NOEMA, and PdBI data were resampled to it. This scale avoids a further resampling of the imaging and samples the F770W PSF with nearly five pixels per FWHM. We fit every pixel within the F770W-detected footprint of GN20 (shown in Fig.~\ref{fig:2D_properties}), which contains 96\% of the F770W flux within $r=1.4\arcsec$, an area of 211~kpc$^{2}$. The depth and extent of the JWST data allow this analysis over more than a thousand (1174) pixels. The footprint corresponds to $\approx$48 resolution elements at the F770W resolution.

To relate the resolved properties to the structure of GN20 we define three regions (Fig.~\ref{Fig:GN20_RGB}): the nucleus, the aperture of radius $0.14\arcsec$ centered on the brightest F770W pixel \citep{Colina2023, Hamed26GN20AGN}, containing 21 pixels (3.7~kpc$^{2}$, one resolution element); the stellar bar, the F560W isophotal ellipse of \citet{Boogaard2026bar} (semi-major axis 2.8~kpc) excluding the nucleus, with 70 pixels; and the UV-bright arm, the largest connected region detected at $\geq3\sigma$ in F150W, with 137 pixels. The remainder of the fitted area (946 pixels) is referred to as the obscured disc. This obscured disc includes the region between the bar and the arm where the rest-frame UV is faint but the 1.1~mm continuum is detected. All pixels are fitted independently with the same grid of models (Section~\ref{sec:resolved_SED}). The faint outskirts are detected in only a few bands and their properties are poorly constrained, so we define a quality criterion and require at least five photometric points with statistical ${\rm S/N}\geq3$, among the HST, NIRCam, MIRI, NOEMA, and PdBI bands and the NIRSpec pseudo-continuum. It is met by 1016 of the 1174 pixels: all those of the nucleus, bar, and arm, and 788 of the 946 in the obscured disc. The other 158 pixels have a median of four detections. Only the 1016 pixels are shown in the maps, whereas the galaxy-wide sums include all 1174. The excluded pixels hold 10\% of the stellar mass, and less than 1\% of the 10~Myr SFR and of the dust mass.

\section{Spatially resolved SED fitting}\label{sec:resolved_SED}

We model the photometry with the Code Investigating GALaxy Emission \citep[\texttt{CIGALE};][]{Boquien2019}, fitting each of the 1174 pixels defined in Section~\ref{sec:data_prep} independently. The same grid of models and priors, listed in Table~\ref{Tab.SED_priors}, is applied to the individual pixels and to the photometry summed over all pixels, which provides an integrated measurement drawn from exactly the same spatial region, photometric apertures and band set as the resolved fits. Using a single model grid for both ensures that any difference between the resolved and integrated quantities reflects the spatial decomposition itself rather than a difference in the parameterization. Two further sets of fits complement this comparison. First, the $r=1.4\arcsec$ aperture fit of \citet{Hamed26GN20AGN}, which includes the \textit{Spitzer} and \textit{Herschel} photometry and a wider dust-emission and torus grid, serves as an independent galaxy-wide reference. Second, the photometry summed over the pixels of each of the three regions of Section~\ref{sec:data_prep} is fitted with the same grid to obtain region-integrated properties. For the nucleus we adopt the core fit of \citet{Hamed26GN20AGN}, which uses the mid-infrared bands needed to constrain the AGN, while for the rest of the galaxy the AGN component is switched off. In these region-integrated fits, the unresolved mid- and far-infrared bands enter as galaxy-wide upper limits, the emission-line fluxes are assigned a 50\% uncertainty to account for aperture and calibration systematics, and bands with ${\rm S/N}<3$ are treated as $3\sigma$ upper limits.

The stellar emission is modeled with the \citet{BC03} library and a \citet{Chabrier2003} initial mass function, with the stellar metallicity fixed to the solar value $Z = 0.02$, since the photometry of individual pixels cannot separate metallicity from age and attenuation, and for consistency with the aperture fits of \citet{Hamed26GN20AGN}. We adopt a delayed star formation history with an optional late burst, the burst being modeled as an episode of constant star formation characterized by its age and by the fraction of stellar mass it contains. The value $f_{\rm burst} = 0$ is included in the grid, so that a single smooth episode remains available to the fit wherever a second component is not required (Section~\ref{sec:outshining}). Parametric star formation histories recover stellar masses, ages and SFRs less accurately than flexible ones \citep{Leja2019}, and delayed models bias the stellar mass by 0.4~dex on average in mock observations of simulated galaxies \citep{Lower2020}. Since the resolved and integrated fits share the same form, this mainly affects the absolute values rather than their comparison. Nebular emission is computed self-consistently from the ionizing photons of the young population, with the ionization parameter free, solar gas metallicity , and an electron density of 100~cm$^{-3}$.

Dust attenuation follows the modified \citet{Calzetti2000, Noll2009} law, in which the color excess of the young population $E(B-V)_{\rm young}$, the reduction factor applied to the old population, and the slope $\delta$ of the power law modifying the shape of the attenuation curve are all varied over the ranges given in Table~\ref{Tab.SED_priors}. The amplitude of the UV bump is set to zero. The slope of the attenuation curve depends on the relative geometry of stars and dust \citep{Hamed23a}. Leaving $\delta$ free follows the treatment adopted by \citet{Hamed26GN20AGN} for the integrated and nuclear apertures of GN20, and is retained here so that the resolved attenuation and stellar masses can be compared directly with the values derived from the aperture fits.\\

Dust emission is described by the \citet{dl2014} templates. At the resolution of the pixel grid, the constraints on the dust continuum are the NOEMA 1.1~mm and PdBI 880~$\mu$m measurements, both of which sample the Rayleigh--Jeans tail, so that the dust luminosity of each pixel is set by the energy balance with the attenuated starlight and the dust mass by the millimeter flux. \citet{Cortzen2020} showed that the far-infrared SED of GN20 is equally well described by cold optically thin dust ($T_{\rm d}=33$~K) or by warmer dust ($T_{\rm d}=52$~K) that becomes optically thick at rest-frame $\sim170\,\mu$m. Recently, \citet{Boogaard2026} find with the resolved NOEMA data that the dust is globally optically thin at $\lambda\gtrsim100\,\mu$m, reaching $\tau=1$ only at $\approx70\,\mu$m within the effective radius. Since the resolved fits use only the optically thin rest-frame 170--220~$\mu$m continuum, their dust masses do not depend on this assumption; the far-infrared peak, where the opacity matters, enters only the aperture fit.\\

The nucleus of GN20 hosts a dust-buried AGN whose torus emission was decomposed by \citet{Hamed26GN20AGN} using the MIRI photometry. These bands cannot be extracted at the resolution of the pixel grid, so the AGN fraction is not constrained by the resolved photometry. We verified this by including the \citet{Fritz2006} torus component in the pixel fits, with the geometry derived for GN20 by \citet{Hamed26GN20AGN}. The fit returns no significant AGN fractions in the rest of the galaxy, while the stellar masses and SFRs are unchanged with respect to fits without the component. We therefore do not implement the AGN model in the rest of the pixels outside of the nucleus. For the nucleus we adopt the core fit of \citet{Hamed26GN20AGN}, in which the AGN accounts for $f_{\rm AGN}=0.34$ of the infrared luminosity within the core (Table~\ref{tab:properties}).

\begin{table}
\centering
\small
\setlength{\tabcolsep}{6pt}
\renewcommand{\arraystretch}{1.12}
\caption{Parameters and priors of the \texttt{CIGALE} models. Values are equally spaced within a given range unless stated otherwise. The same grid is used for the resolved pixels and for the photometry summed over the pixels; the \citet{Fritz2006} AGN component, with the torus geometry fixed to the values of \citet{Hamed26GN20AGN}, is included only in the core fit, as described in the text.}
\label{Tab.SED_priors}
\begin{tabular}{lr}
\toprule
Parameter & Values \\
\midrule
\rowcolor{gray!8} \multicolumn{2}{l}{\textit{SFH: delayed with late burst}} \\
$\tau_{\rm main}$ [Myr] & 100, 500, 1000 \\
age$_{\rm main}$ [Myr] & 20 values in [20, 1500] \\
$\tau_{\rm burst}$ & continuous (constant SFR) \\
age$_{\rm burst}$ [Myr] & 5 values in [1, 20] \\
$f_{\rm burst}$ & 5 values in [0, 0.5] \\
\rowcolor{gray!8} \multicolumn{2}{l}{\textit{Stellar populations \citep{BC03}}} \\
IMF & \citet{Chabrier2003} \\
metallicity $Z$ & 0.02 \\
separation age [Myr] & 10 \\
\rowcolor{gray!8} \multicolumn{2}{l}{\textit{Nebular emission}} \\
$\log U$ & 6 values in [$-3$, $-1$] \\
electron density $n_e$ [cm$^{-3}$] & 100 \\
Lyman-continuum escape fraction & 0 \\
\rowcolor{gray!8} \multicolumn{2}{l}{\textit{Dust attenuation: modified \citet{Calzetti2000}}} \\
$E(B-V)_{\rm young}$ [mag] & 20 values in [0, 3] \\
$E(B-V)_{\rm old}/E(B-V)_{\rm young}$ & 5 values in [0.2, 1] \\
power-law slope $\delta$ & 6 values in [$-0.4$, 0.6] \\
UV bump amplitude & 0 \\
\rowcolor{gray!8} \multicolumn{2}{l}{\textit{Dust emission \citep{dl2014}}} \\
$q_{\rm PAH}$ [\%] & 0.47, 1.19, 2.50 \\
$U_{\rm min}$ & 5 values in [10, 40] \\
power-law slope $\alpha$ & 1, 1.5, 2 \\
illuminated fraction $\gamma$ & 0, 0.1, 0.2 \\
\bottomrule
\end{tabular}
\end{table}

The fits use the PSF-matched HST/ACS, NIRCam and MIRI F560W and F770W photometry, the NIRSpec pseudo-continuum points of Section~\ref{sec:data_prep}, the H$\alpha$+[N\,\textsc{ii}] and [S\,\textsc{ii}] line fluxes measured from the NIRSpec cube, and the NOEMA and PdBI continuum measurements. The longer-wavelength MIRI, \textit{Spitzer} and \textit{Herschel} photometry cannot be extracted per pixel and enters each fit only as a galaxy-wide upper limit. Bands with ${\rm S/N}<3$ are treated as $3\sigma$ upper limits, which is the case for the HST bands and the shortest NIRSpec slices in most pixels and for the millimeter continuum in the outer disc, and a systematic uncertainty of 15\% is added in quadrature to all fluxes. For each pixel we record the Bayesian estimate and uncertainty of every physical property together with the reduced $\chi^2$ of the best fit. Resolved totals are the sums over the pixels of the stellar mass, SFR, dust mass and dust luminosity. For the attenuation we quote the effective value of the summed light, $A^{\rm eff}=-2.5\log(\Sigma L_{\rm attenuated}/\Sigma L_{\rm intrinsic})$, which is what a fit to the integrated light would measure.

\section{Results and discussion}\label{sec:results}

\subsection{Resolved physical properties}\label{sec:SED_fit_results}
The \texttt{CIGALE} fits converge across the full pixel grid, with a median reduced $\chi^2$ of $0.81$, so no pixel is excluded on fit-quality grounds. Pixels with fewer than five detected bands are discarded in the analysis. Figure~\ref{fig:2D_properties} shows the results of the resolved SED fitting, with NOEMA 1.1~mm continuum, the VLA CO(2--1) and the MIRI/MRS Pa$\alpha$ emission overlaid as independent tracers of the dust, the molecular gas and the ionized gas, and the three regions of Section~\ref{sec:data_prep} outlined. Table~\ref{tab:properties} lists the galaxy-wide and region-integrated fits.

\subsubsection{Stellar mass, star formation and age}

The stellar mass is strongly concentrated and follows the 1.1~mm dust continuum. The nucleus and the bar occupy 8\% of the fitted area but hold 31\% of the stellar mass, with median stellar mass surface densities of $10^{9.9}$ and $10^{9.6}\,M_\odot\,{\rm kpc}^{-2}$, against $10^{8.9}\,M_\odot\,{\rm kpc}^{-2}$ in the obscured disc and $10^{8.7}\,M_\odot\,{\rm kpc}^{-2}$ in the F150W-bright arm, which holds only 6\% of the mass. These are also the most obscured regions of the galaxy: the stellar attenuation of the nucleus and bar reaches $A_V\simeq4$~mag (Sect.~\ref{sec:dust_att}, Table~\ref{tab:properties}), which suppresses their rest-frame optical light by more than an order of magnitude, so that the NIRCam images are dominated by the weakly obscured arm and outer disc \citep{Bik2024, Crespo-Gomez2024}. Much of this stellar mass is recovered by the MIRI bands, which probe the less attenuated rest-frame near-infrared, and by the far-infrared dust continuum, which constrains the attenuation through energy balance of these regions, except for stars that are fully hidden (Sect.~\ref{sec:dust_att}). The resolved total (i.e. summed over all pixels) stellar mass is $\log(M_\star/M_\odot)=11.39\pm0.04$, where the uncertainty accounts for the correlation of the pixels within a resolution element.

Star formation over the last 10~Myr is likewise centrally concentrated. Of the resolved total ${\rm SFR}_{10}=1970\pm170\,M_\odot\,{\rm yr}^{-1}$, the nucleus and bar produce 50\% at $\Sigma_{\rm SFR}=50$--$90\,M_\odot\,{\rm yr}^{-1}\,{\rm kpc}^{-2}$, the obscured disc 44\% spread over 140~kpc$^2$, and the arm 6\%. We quote the 10~Myr average throughout, since it is the shortest timescale to which the data are sensitive: the H$\alpha$ flux and the nebular continuum respond to the star formation of the last $\sim$10~Myr, whereas the rest-frame ultraviolet integrates over $\sim$100~Myr. The instantaneous rate depends on the detailed shape of the burst, which the photometry does not constrain. Over 100~Myr the total is $423\,M_\odot\,{\rm yr}^{-1}$ and the distribution is more uniform (nucleus and bar 30\%, arm 15\%, and the remaining 55\% in the obscured disc), which means that the central starburst is recent while the arm has been forming stars at a declining rate. The ratio of the two timescales, ${\rm SFR}_{10}/{\rm SFR}_{100}\simeq4.7$ galaxy-wide, is the burstiness that the H$\alpha$-to-UV ratio measures in integrated studies, and it is driven by the inner 3~kpc.

The specific SFR map (Fig.~\ref{fig:2D_properties}, top right panel) clearly separates the regions. The pixel medians are $\log({\rm sSFR}_{10}/{\rm yr}^{-1})=-7.9$ in the nucleus and in the bar, $-8.2$ in the arm and $-8.5$ in the obscured disc. The stellar-mass-weighted average, which is by definition the ratio of the summed SFR to the summed stellar mass, is $-7.9$ in the nucleus and bar, $-8.1$ in the arm, $-8.2$ in the obscured disc and $-8.1$ for the galaxy as a whole. The fit to the integrated photometry, which is flux-weighted, gives $-7.8$, because it misses half of the stellar mass (Section~\ref{sec:outshining}). Relative to the main sequence at $z=4$ evaluated at the total stellar mass of GN20, $\log({\rm sSFR}/{\rm yr}^{-1})=-8.6$ \citep{Speagle2014}, the pixel medians of the nucleus and bar lie 0.7~dex above, those of the arm 0.4~dex and of the obscured disc 0.16~dex, and the mass-weighted value of the galaxy as a whole 0.5~dex. GN20 is thus a disc, whose typical pixel forms stars at close to the main-sequence rate, with a bar-fed starburst in its center. It is this starburst, within the inner $\sim$3~kpc, that drives the classification of GN20 as a starburst when only its integrated properties are considered.

The region-integrated fits give mass-weighted ages of $240\pm120$~Myr for the core, $180\pm130$~Myr for the bar and $270\pm60$~Myr for the arm (Table~\ref{tab:properties}), equal within the uncertainties, with the onset of star formation 0.5--1~Gyr ago, in agreement with the 250--300~Myr found for the bar and the core by \citet{Boogaard2026bar}. The nucleus hosts a recent burst, with a young-mass fraction of 11\% and a burst fraction (the share formed in the late constant-SFR episode of the model) of 0.11, whereas the bar and the arm have burst fractions of only 0.02 and 0.05. The arm is a structure assembled within the last $\sim$300~Myr, as expected for an arm induced by the bar or by an interaction. The closest candidate is GN20b, a galaxy at $z=4.065$ detected in H$\alpha$ at a projected separation of $\approx$12~kpc to the north-west of GN20, with faint H$\alpha$ emission between the two that may indicate a past or ongoing interaction \citep{Ubler2024}. The other known members of the GN20 overdensity \citep{Daddi2009}, GN20.2a and GN20.2b, lie at 150--200~kpc and are not expected to affect the kinematics of GN20 significantly \citep{Ubler2024}. The burst component is absent over the disc as well (median $f_{\rm burst}=0.02$ in its pixels), and its mass-weighted mean over the galaxy is 0.06.

\subsubsection{Dust attenuation and dust mass}\label{sec:dust_att}

The SED-derived attenuation of the stellar continuum is highest in the bar and the core, $A_V=4.5\pm0.2$ and $4.1\pm0.2$~mag ($A_{\rm FUV}=7.5$ and 10.1~mag), respectively, and lowest in the arm, $1.1\pm0.3$~mag (Table~\ref{tab:properties}). The map (Fig.~\ref{fig:2D_properties}) shows this contrast at the pixel level, with $A_V$ declining within the obscured disc from $\approx$3.4~mag at 2--3~kpc to 2.3~mag beyond 4~kpc. The effective attenuation of the summed rest-frame $V$-band light of all pixels, $-2.5\log(\Sigma L_{V,{\rm att}}/\Sigma L_{V,{\rm int}})$, is $A_V=2.7$~mag, against $2.4$~mag from the fit to the integrated photometry. The integrated value is biased low because the integrated SED is weighted by luminosity. The nucleus and bar, which hold a third of the total stellar mass behind $A_V\simeq4$~mag, contribute only a few percent of the rest-frame UV and optical light, so the attenuation of the mass-dominant population is not recoverable from the integrated photometry. The resolved values are subject to the same bias below the resolution element. The radiative-transfer model of \citet{Boogaard2026} implies columns of $A_V\approx23$~mag, well above the 4~mag of the core and bar, so the stellar light must escape through the less obscured sight lines of a patchy medium. Our $A_V$ are therefore lower limits to the attenuation through the full column, and the stellar mass is a lower limit if stars are fully hidden behind it. The attenuation thus drops by $\approx$2~mag from the core and bar ($A_V\simeq4$--4.5~mag) to beyond 4~kpc ($A_V\simeq2.3$~mag). Such a central concentration is also found in massive star-forming galaxies at $z\sim1$--2.5 \citep{Wuyts2012}, and in GN20 it follows the compact molecular gas reservoir (Section~\ref{sec:tdep}). The ratio of the old to the young color excess has a median of 0.4 over the pixels, consistent with the two-component geometry of \citet{CharlotFall2000} in which the older stars are seen through about half the dust column of the young ones. The slope $\delta$ of the attenuation curve is poorly constrained per pixel ($-0.1\pm0.2$ in the nucleus and bar, consistent with \citealt{Calzetti2000}), whereas the higher signal-to-noise fit to the bar prefers a flatter curve ($\delta=0.39\pm0.05$), as found for DSFGs by \citet{LoFaro2017}. A flatter curve raises the near-infrared attenuation and therefore the stellar mass, which accounts for part of the difference with \citet{Boogaard2026bar} (Sect.~\ref{sec:outshining}).

The dust mass and luminosity are consistent across all our fits and with the literature. The dust mass summed over the pixels, $\log(M_{\rm dust}/M_\odot)=9.65$, agrees within 0.05~dex with the integrated (9.69) and aperture (9.70) fits, since all three are set by the 1.1~mm flux, within 0.1~dex with the optically thin modified-black-body value of \citet{Cortzen2020} ($9.59\pm0.10$, $T_{\rm d}=33$~K), and lies 0.1~dex below the $\log(M_{\rm dust}/M_\odot)=9.76$--9.77 of the radiative-transfer model of \citet{Boogaard2026}. It lies 0.3~dex above the general radiative-transfer solution of \citet{Cortzen2020} ($9.31\pm0.16$, $T_{\rm d}=52$~K), a difference that reflects the dust temperature and opacity assumed by each model rather than the data (the \citealt{dl2014} templates with a minimum radiation-field intensity, in units of the local interstellar radiation field, of $U_{\rm min}=10$--40 correspond to $T_{\rm d}\approx30$~K). The implied gas-to-dust ratio, $\approx$65 with the molecular gas mass of Section~\ref{sec:tdep}, is close to the $\approx$50 of \citet{Boogaard2026} and well below the Milky Way value, as they discuss. The dust luminosity, $\log(L_{\rm dust}/L_\odot)=13.18$ resolved and 13.12--13.17 integrated, likewise agrees with the $13.15$--$13.20$ of \citet{Cortzen2020} and with \citet{Boogaard2026}. The dust mass follows the NOEMA continuum: 76\% of it lies where the 1.1~mm surface brightness exceeds 0.23~mJy\,beam$^{-1}$ ($15\sigma$ , 9\% of the peak), an area that is essentially the bar and the nucleus. These two regions hold $10^{9.17}$ and $10^{8.96}\,M_\odot$ of dust, half of the total in 8\% of the fitted area, whereas the arm holds $10^{8.74}\,M_\odot$ and 8\% of the dust luminosity (Table~\ref{tab:properties}).

\begin{figure}[]
\centering
\includegraphics[width=0.5\textwidth]{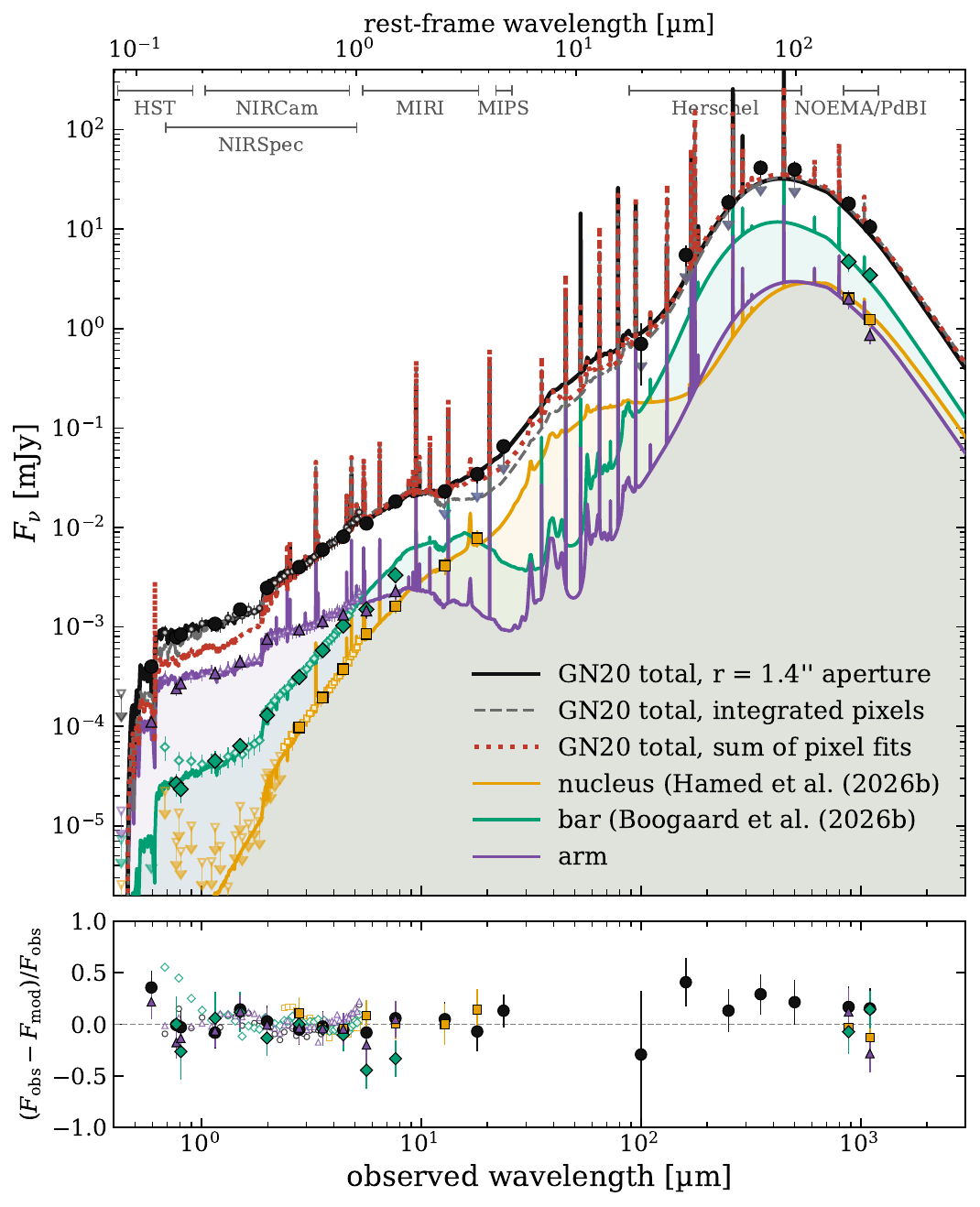}
\caption{Observed spectral energy distribution of GN20 and of its main structural components. Black circles show the photometry within the $r=1.4\arcsec$ aperture, with the best-fit CIGALE model as the solid black line; the dashed grey line is the fit to the photometry integrated over all the pixels, and the dotted red line the sum of the per-pixel best-fit models. Coloured lines and symbols show the region-integrated photometry and best-fit models of the nucleus (amber squares; fit from \citealt{Hamed26GN20AGN}), the stellar bar (green diamonds) and the arm (purple triangles). Filled symbols are detections, small open symbols the NIRSpec/IFU continuum slices, and arrows $3\sigma$ upper limits in the color of the corresponding data set. The wavelength coverage of each instrument is indicated along the top. The bottom panel shows the fractional residuals $(F_{\rm obs}-F_{\rm mod})/F_{\rm obs}$ of the detections with respect to their own fit (aperture fit for the total).}\label{fig:sed_comparison}
\end{figure}

\subsubsection{Summary of the resolved structure}

Taken together, the resolved fits separate GN20 into three structures with distinct properties. The nucleus and the bar hold a third of the stellar mass and half of the dust mass in 8\% of the area, are the most obscured regions ($A_V\simeq4$~mag), and currently form stars at the highest rate per unit area and per unit mass, with a specific SFR 0.7~dex above the main sequence of star-forming galaxies at $z\sim4$, more than twice its intrinsic scatter of $\approx$0.3~dex \citep{Speagle2014}. The nucleus also hosts the AGN identified by \citet{Hamed26GN20AGN}, coincident with the F770W peak and with the broad H$\alpha$ component of \citet{Ubler2024}, which contributes $\approx$9\% of GN20's infrared luminosity and is spatially unresolved (Section~\ref{sec:resolved_SED}).  The obscured disc holds half of the mass and of the current star formation at a near main-sequence rate behind $A_V\simeq2$~mag. The arm is young and the least obscured region ($A_V\simeq1.1$~mag), and holds 6\% of the total stellar mass of GN20. Summed over its pixels, it contributes 15\% of the 100~Myr SFR but only 6\% of the 10~Myr SFR, with a specific SFR between those of the nucleus and bar and of the disc. The peaks of the stellar mass, the star formation and the dust therefore coincide in the inner 3~kpc, but their extents differ. Stellar mass and dust are confined there, whereas large fractions of the current (50$\%$) and 100-Myr (70$\%$) star formation take place in the disc and the arm. In integrated photometry all of these structures collapse into a single luminosity-weighted measurement, which is the physical origin of the stellar-mass bias quantified in Section~\ref{sec:outshining}.

\subsection{Resolved versus integrated stellar mass: quantifying outshining}\label{sec:outshining}

\begin{table*}
\centering
\large
\setlength{\tabcolsep}{4pt}
\renewcommand{\arraystretch}{1.12}
\caption{Physical properties of GN20 from the resolved, integrated, and aperture fits, and from the fits to the core, bar, and arm.}
\label{tab:properties}
\begin{tabular}{lcccccc}
\toprule
 & \multicolumn{3}{c}{Galaxy-wide} & \multicolumn{3}{c}{Regions} \\
\cmidrule(lr){2-4} \cmidrule(lr){5-7}
Property & Resolved & Integrated & $r=1.4\arcsec$ aperture & Core$^{a}$ & Bar & Arm \\
\midrule
\rowcolor{gray!8} \multicolumn{7}{l}{\textit{Stellar populations}} \\
$\log M_\star$ [M$_\odot$] & $11.39 \pm 0.01$ & $11.08 \pm 0.02$ & $11.22 \pm 0.06$ & $10.16 \pm 0.08$ & $11.10 \pm 0.06$ & $10.17 \pm 0.14$ \\
SFR$_{10}$ [M$_\odot$\,yr$^{-1}$] & $1968 \pm 34$ & $1848 \pm 100$ & $2033 \pm 249$ & $162 \pm 42$ & $544 \pm 264$ & $119 \pm 58$ \\
SFR$_{100}$ [M$_\odot$\,yr$^{-1}$] & $423 \pm 6$ & $369 \pm 18$ & $535 \pm 248$ & $52.9 \pm 9.9$ & $245 \pm 43$ & $62 \pm 7$ \\
$\log$ sSFR$_{10}$ [yr$^{-1}$]$^{b}$ & $-8.10 \pm 0.01$ & $-7.81 \pm 0.03$ & $-7.91 \pm 0.08$ & $-7.95 \pm 0.14$ & $-8.37 \pm 0.22$ & $-8.10 \pm 0.25$ \\
age$_{M_\star}$ [Myr] & $683 \pm 11$ & $892 \pm 132$ & $477 \pm 252$ & $243 \pm 116$ & $175 \pm 126$ & $269 \pm 60$ \\
$f_{\mathrm{burst}}$ & $0.06 \pm 0.01$ & $0.20 \pm 0.01$ & $0.13 \pm 0.05$ & $0.11 \pm 0.03$ & $0.02 \pm 0.03$ & $0.05 \pm 0.01$ \\
\rowcolor{gray!8} \multicolumn{7}{l}{\textit{Dust}} \\
$A_V$ [mag] & $2.70 \pm 0.01$ & $2.38 \pm 0.03$ & $2.60 \pm 0.21$ & $4.14 \pm 0.15$ & $4.48 \pm 0.24$ & $1.13 \pm 0.33$ \\
$A_{\mathrm{FUV}}$ [mag] & $6.57 \pm 0.29$ & $4.83 \pm 0.03$ & $4.66 \pm 0.25$ & $10.1 \pm 0.3$ & $7.46 \pm 0.41$ & $2.46 \pm 0.39$ \\
$\log L_{\mathrm{dust}}$ [L$_\odot$] & $13.18 \pm 0.01$ & $13.12 \pm 0.02$ & $13.17 \pm 0.07$ & $12.10 \pm 0.09$ & $12.72 \pm 0.07$ & $12.07 \pm 0.07$ \\
$\log M_{\mathrm{dust}}$ [M$_\odot$] & $9.65 \pm 0.01$ & $9.69 \pm 0.05$ & $9.70 \pm 0.13$ & $8.96 \pm 0.12$ & $9.17 \pm 0.10$ & $8.74 \pm 0.13$ \\
\hline
$\chi^2_\nu$ of the SED fit & $0.81$ & $1.02$ & $0.42$ & $0.43$ & $0.58$ & $0.45$ \\
\hline
\rowcolor{gray!8} \multicolumn{7}{l}{\textit{Ionized and molecular gas (this work)}} \\
$A_V^{\mathrm{neb}}$ [mag]$^{c}$ & $3.43 \pm 0.09$ & $2.29 \pm 0.14$ & -- & $3.3 \pm 0.4$ & $3.4 \pm 0.2$ & $1.4 \pm 0.7$ \\
$\log M_{\mathrm{H}_2}$ [M$_\odot$]$^{d}$ & $11.47 \pm 0.01$ & $11.47 \pm 0.01$ & $11.47 \pm 0.01$ & $10.27 \pm 0.02$ & $10.71 \pm 0.01$ & $10.52 \pm 0.02$ \\
$t_{\mathrm{dep}}$ [Myr]$^{d}$ & $149 \pm 3$ & $159 \pm 9$ & $144 \pm 18$ & $115 \pm 29$ & $92 \pm 21$ & $194 \pm 32$ \\
$f_{\mathrm{gas}}^{\;d}$ & $0.54 \pm 0.01$ & $0.71 \pm 0.01$ & $0.64 \pm 0.03$ & $0.56 \pm 0.05$ & $0.41 \pm 0.01$ & $0.65 \pm 0.03$ \\
\bottomrule
\end{tabular}
\tablefoot{Bayesian estimates with $1\sigma$ uncertainties. The resolved column gives the sums over the pixels, the effective attenuations, the mass-weighted age and burst fraction, and the median reduced $\chi^2$ of the pixels. Its uncertainties treat the pixels as independent and are statistical lower limits; the correlation within a resolution element increases them by a factor of about 5. $^{(a)}$ From \citet{Hamed26GN20AGN}. $^{(b)}$ Ratio of the SFR and stellar mass of the same column, not the pixel medians quoted in the text. $^{(c)}$ From the co-added line fluxes (Sect.~\ref{sec:nebular_av}): 39 cells detected in both lines (resolved), all 143 cells of the footprint (integrated), and the cells of each region; the arm is a marginal ($2.4\sigma$) Pa$\alpha$ detection. $^{(d)}$ With $\alpha_{\mathrm{CO}}=1.1$ (Sect.~\ref{sec:tdep}). The galaxy-wide columns share the total gas mass of the CO map, and the regions use their CO-detected pixels. The depletion time is $M_{\mathrm{H}_2}/\mathrm{SFR}_{10}$ and the gas fraction is $M_{\mathrm{H}_2}/(M_{\mathrm{H}_2}+M_\star)$, with the values of the same column. Uncertainties are statistical; those of $\alpha_{\mathrm{CO}}$ ($1.1\pm0.6$; \citealt{Hodge2013}) and of the CO flux scale (0.2~dex) shift all gas masses and depletion times together by up to 0.25~dex.}
\end{table*}

The resolved total stellar mass is the sum of the per-pixel Bayesian estimates in linear units over all pixels, and gives $\log(M_{\star,{\rm res}}/M_\odot) = 11.39\pm0.04$. The fit to the integrated photometry of the same pixels, with the identical grid, gives $11.08\pm0.02$. The resolved analysis therefore recovers twice as much stellar mass (0.31~dex) as the integrated fit of the same data, and this is our measurement of the outshining bias. Using the NIRSpec PRISM spectrum alone (rest-frame 0.19--1.02~$\mu$m) with no MIRI and FIR data, \citet{Ulivi2026} find a larger resolved mass for GN20, $\log(M_\star/M_\odot)=11.99^{+0.04}_{-0.13}$, and integrated masses of up to $\log(M_\star/M_\odot)=11.48$. Their higher masses likely reflect three differences. Without the MIRI and millimeter data, the attenuation of the obscured regions is not constrained by energy balance and the degeneracy between dust and stellar age allows higher mass-to-light ratios, as \citet{Ulivi2026} note. Their non-parametric star formation histories typically produced higher masses than parametric ones by 0.1--0.3~dex \citep{Leja2019}. Finally, their models do not include an AGN component, so any AGN emission in the nucleus is attributed to stars. Despite these differences, their analysis confirms that the spatially resolved stellar mass of GN20 exceeds the integrated one.

Two signatures identify outshining as the origin of the difference between the resolved and integrated masses. The integrated fit assigns 14\% of the stellar mass to stars younger than 10~Myr, against 8\% in the resolved fit. It also requires a burst fraction of 0.20, against 0.06 in the resolved fit, where the burst is confined to the core and bar (as in \citealt{Ulivi2026}). A single SED covering the whole galaxy must reproduce at the same time the extended star formation of the disc and the old, obscured population of the center. It does so by placing more mass in a recent burst at the expense of the older population. The mass that the integrated fit misses is therefore older stellar mass. This is not the classical case in which young stars outshine old ones throughout the galaxy. The arm, which dominates the rest-frame ultraviolet and optical light, holds only 6\% of the 10~Myr SFR, while half of the star formation lies in the core and bar behind $A_V\gtrsim4$~mag together with the older population. It is the obscuration of the center that lets a small, weakly obscured fraction of the young stars dominate the integrated light. The obscuration-driven outshining is described by \citet{Li2026} and \citet{Hamed2026outshining} for submillimeter galaxies \citep[see also][]{Boogaard2026bar}. This bias cannot be identified from the integrated photometry alone (Fig.~\ref{fig:sed_comparison}). Redward of rest-frame 0.5~$\mu$m, where every pixel is detected, the resolved model and the two integrated models agree to within 10\% and fit the data equally well, while differing by a factor of two in stellar mass. Blueward of rest-frame 0.4~$\mu$m, the resolved model lies 20--40\% below the aperture photometry because most pixels enter those bands as upper limits; this does not affect the mass, which is set by the rest-frame near-infrared.

A difference of a factor of two is modest for a galaxy with $A_V\simeq4$~mag over its mass-dominant regions and a $2\times10^3\,M_\odot\,{\rm yr}^{-1}$ starburst, and it follows from the wavelength coverage. MIRI F560W and F770W bands sample the rest-frame 1.1--1.5~$\mu$m, where the mass-to-light ratio varies by less than a factor of two between a 100~Myr and a 1~Gyr population and the attenuation of the detected stars is only 1--2~mag. The offset lies within the $0.2$--$0.5$~dex found for high-redshift galaxies \citep{Sorba2018, Arteaga2023, arteaga2024, Hamed2026outshining, Ulivi2026}, and is consistent with the $\approx$0.4~dex change in the masses of massive $z>3$ galaxies when MIRI is added \citep{Wang2024} and with the up to 1~dex uncertainty of the mass-to-light ratio of optically dark galaxies when the attenuation law and the star-formation history are unconstrained \citep{Lapasia2026}.

For the bar alone, our region-integrated fit gives $\log(M_\star/M_\odot)=11.10\pm0.06$, 0.25--0.35~dex above the $10^{10.77}$--$10^{10.85}\,M_\odot$ of \citet{Boogaard2026bar} from \texttt{CIGALE} and \texttt{MAGPHYS}, whereas the mass-weighted ages agree (Sect.~\ref{sec:SED_fit_results}). At $A_V\simeq4.5$~mag, the stellar mass is set by the rest-frame near-infrared alone, where the mass-to-light ratio depends on the attenuation assigned to the old population, which the photometry constrains only to a factor of $\sim$2 \citep[see also][]{Lapasia2026}. Our bar region is also larger than the two apertures in \citet{Boogaard2026bar} and comprises the full F560W isophotal ellipse. The two measurements are consistent within this uncertainty.

The resolved stellar mass changes the position of GN20 in several diagnostics. At $\log(M_\star/M_\odot)=11.39$ it lies 0.5~dex above the $z\sim4$ main sequence with its 10~Myr SFR and on it with its 100~Myr SFR \citep{Speagle2014, Schreiber15}. This is common in dusty star-forming galaxies, where a recent burst on an older disc moves a galaxy above the main sequence only with a short-timescale SFR indicator, and an old population more obscured than the young one leads integrated fits to underestimate the mass. Combined with $M_{\rm H_2}=2.9\times10^{11}\,M_\odot$ (Section~\ref{sec:tdep}), the baryonic mass of $5.4\times10^{11}\,M_\odot$ matches the dynamical mass of $(5.4\pm2.4)\times10^{11}\,M_\odot$ from the CO kinematics \citep{Hodge2013}, leaving room for dark matter only within the uncertainties. \citet{Ubler2024} also find a low dark matter fraction within the effective radius ($\leq0.3$, neglecting atomic gas), with a baryonic mass from their fiducial H$\alpha$ dynamical model, $\log(M_{\rm bar}/M_\odot)=11.4$, lower than ours by 0.3~dex. The agreement improves to 0.2~dex with their model that includes a radial inflow of 130~km\,s$^{-1}$, $\log(M_{\rm bar}/M_\odot)=11.5\pm0.1$, which also gives a slightly better fit to the velocity field and may be related to the bar identified later \citep{Boogaard2026bar}. The remaining difference is within the systematic uncertainties of the CO flux scale and $\alpha_{\rm CO}$. The dynamical mass also limits the stellar mass that could be hidden behind the high $A_V$ columns of the center, and within its $1\sigma$ upper bound and with the measured gas mass, the stellar mass cannot exceed $\log(M_\star/M_\odot)\approx11.7$, so at most a factor of two remains undetected. The gas fraction decreases from 0.71 with the integrated mass to 0.54 with the resolved one (Table~\ref{tab:properties}), so that stars and gas contribute about equally to the baryonic budget. The central stellar surface density, $\log(\Sigma_{M_\star}/M_\odot\,{\rm kpc}^{-2})=9.6$ from the core fit that includes the AGN \citep{Hamed26GN20AGN}, is similar to the cores of compact quiescent galaxies at $z\sim1$--2 \citep{Barro2013, Toft2014}, consistent with GN20 assembling such a core (Section~\ref{sec:results}). The AGN contributes $\approx$9\% of the infrared luminosity of GN20 \citep{Hamed26GN20AGN}, and the core holds 6\% of the stellar mass, so its effect on the galaxy-wide properties is negligible.

\subsection{Resolved nebular attenuation in GN20}\label{sec:nebular_av}

We combine the NIRSpec and MIRI/MRS integral-field spectroscopy of GN20 (Section~\ref{sec:data}) to construct the first spatially resolved map of its nebular attenuation from the H$\alpha$/Pa$\alpha$ recombination-line ratio, and we compare it in Section~\ref{sec:neb_vs_stellar} with the stellar-continuum attenuation of the SED fits. The G395H cube resolves the narrow H$\alpha$ emission of the star-forming gas from the broad nuclear component, and Pa$\alpha$ at rest-frame 1.876~$\mu$m suffers five times less attenuation than H$\alpha$, so the two lines together probe the ionized gas through columns inaccessible to the Balmer decrement. Even Pa$\alpha$, however, escapes only from the less obscured parts of the star-forming regions. The decrement measures the attenuation of the gas from which both lines emerge, not that of the regions whose recombination emission does not reach us, which in GN20 host most of the star formation (Section~\ref{sec:neb_vs_stellar}).

\begin{figure}[]
\centering
\includegraphics[width=0.49\textwidth]{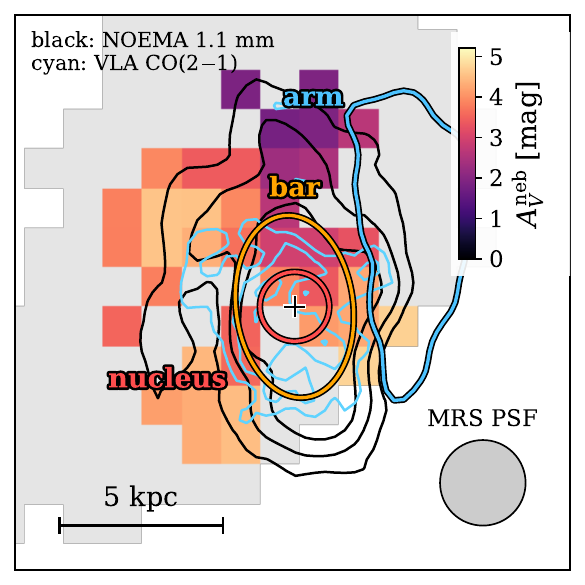}
\caption{Resolved nebular attenuation $A_V^{\rm neb}$ of GN20 from the narrow component ratio on the native $0.17\arcsec$ MIRI/MRS grid. H$\alpha$ (NIRSpec/IFU; \citealt{Ubler2024}) has been PSF-matched to the MRS resolution (FWHM${\approx}0.37\arcsec$, $\approx2.6$\,kpc) and reprojected onto the Pa$\alpha$ grid \citep{Bik2024}; only the 39 cells with H$\alpha\geq5\sigma$ and Pa$\alpha\geq2\sigma$ are shown in color (Sect.~\ref{sec:nebular_av}). The cross marks the F770W peak \citep{Colina2023}, the orange ellipse the stellar bar \citep{Boogaard2026bar}, the red circle the nucleus from \citet{Hamed26GN20AGN}, and the blue outline the UV-bright arm. Black contours show the NOEMA 1.1\,mm continuum at 7, 15 and 30$\sigma$ \citep{Boogaard2026}; cyan contours the VLA CO(2--1) emission at 31, 46.5 and 62\,mJy\,beam$^{-1}$\,km\,s$^{-1}$ \citep{Hodge2013}. The bar shows 5\,kpc ($0.71\arcsec$ at $z=4.055$) and the grey circle the MRS PSF FWHM. Light grey squares mark the cells where H$\alpha$ is detected at $\geq5\sigma$ but Pa$\alpha$ does not meet our detection criterion.}
\label{Fig.nebularAV}
\end{figure}

We build the narrow-line H$\alpha$ map by fitting each spaxel of the G395H cube, after subtracting a first-order continuum, with a narrow H$\alpha$+[\ion{N}{ii}] complex of common velocity and width ($\sigma=30$--200\,km\,s$^{-1}$) and, within $0.8\arcsec$ of the nucleus, an additional broad H$\alpha$ component, whose FWHM was allowed to vary within 700--2100\,km\,s$^{-1}$, the range measured by \citet{Ubler2024}. Only the narrow flux enters the decrement, since the broad component traces the AGN broad line region rather than the star-forming gas. No broad Pa$\alpha$ component is detected at the sensitivity of the MRS data, so the Pa$\alpha$ map traces the narrow emission. Any undetected broad component would raise $A_V^{\rm neb}$ only in the two to three nuclear cells and would not affect the galaxy-wide values. The H$\alpha$ uncertainty of each MRS cell is measured from the rms of the PSF-matched map in line-free areas, since the smoothing correlates neighboring spaxels.

We match H$\alpha$ and Pa$\alpha$ to a common resolution and grid before forming their ratio. The NIRSpec PSF near H$\alpha$ (FWHM${\approx}0.12\arcsec$) is sharper than the MRS PSF at Pa$\alpha$ (FWHM${\approx}0.37\arcsec$), so we convolve the H$\alpha$ map with a Gaussian kernel of ${\rm FWHM}=\sqrt{0.37^2-0.12^2}\arcsec=0.35\arcsec$ at its native $0.05\arcsec$ sampling, and reproject it onto the native Pa$\alpha$ grid. The Pa$\alpha$ map is used at its native resolution and pixel scale to avoid the resampling losses inherent to rotating the oriented MRS footprint onto another grid.
 
From the matched maps we compute the observed H$\alpha$/Pa$\alpha$ flux ratio and convert it to attenuation assuming an intrinsic ratio $\mathrm{H\alpha}/\mathrm{Pa\alpha}=8.45$ ($T_e=10^4$\,K, $n_e=10^2$\,cm$^{-3}$; \citealt{Osterbrock2006}). No electron density measurement is available for GN20, but the intrinsic ratio changes by less than 2\% between $10^2$ and $10^4$\,cm$^{-3}$, negligible compared with the measurement errors. We adopt the \citet{Cardelli1989} extinction law with $R_V=4.05$, the value of the \citet{Calzetti2000} curve used for the stellar continuum, so that nebular and stellar $A_V$ are on the same scale. With the Galactic $R_V=3.1$, $A_V^{\rm neb}$ changes by less than 1\%. We derive \begin{equation}
E(B-V)_{\rm neb} = \frac{2.5}{k(\mathrm{Pa\alpha})-k(\mathrm{H\alpha})}\, \log_{10}\!\left[\frac{f_{\mathrm{H\alpha}}/f_{\mathrm{Pa\alpha}}}{8.45}\right],
\label{eq:av_decrement}
\end{equation} where $k(\lambda)=A_\lambda/E(B-V)$ is the extinction curve at the wavelength of each line, with $k(\mathrm{H\alpha})=3.40$ and $k(\mathrm{Pa\alpha})=0.65$, and $A_V=R_V\times E(B-V)$. $A_V$ is almost independent of the adopted curve, whereas $E(B-V)$ is not; for the comparison with the literature in Section~\ref{sec:neb_vs_stellar} we convert to the \citet{Cardelli1989} $R_V=3.1$ nebular color excess, $E(B-V)_{\rm neb}=A_V^{\rm neb}/3.1$. We retain cells where the narrow H$\alpha$ is detected at $\geq5\sigma$, the H$\alpha$ cube covers at least half of the cell, and Pa$\alpha$ is $\geq2\sigma$ in contiguous groups of at least four cells (one MRS resolution element); the Pa$\alpha$ map itself reaches S/N $\geq3$ in 21 cells. 39 cells satisfy these criteria. Integrated attenuations are obtained by co-adding both lines over a set of cells and forming the ratio of the summed fluxes.

\begin{figure}[]
\centering
\includegraphics[width=0.5\textwidth]{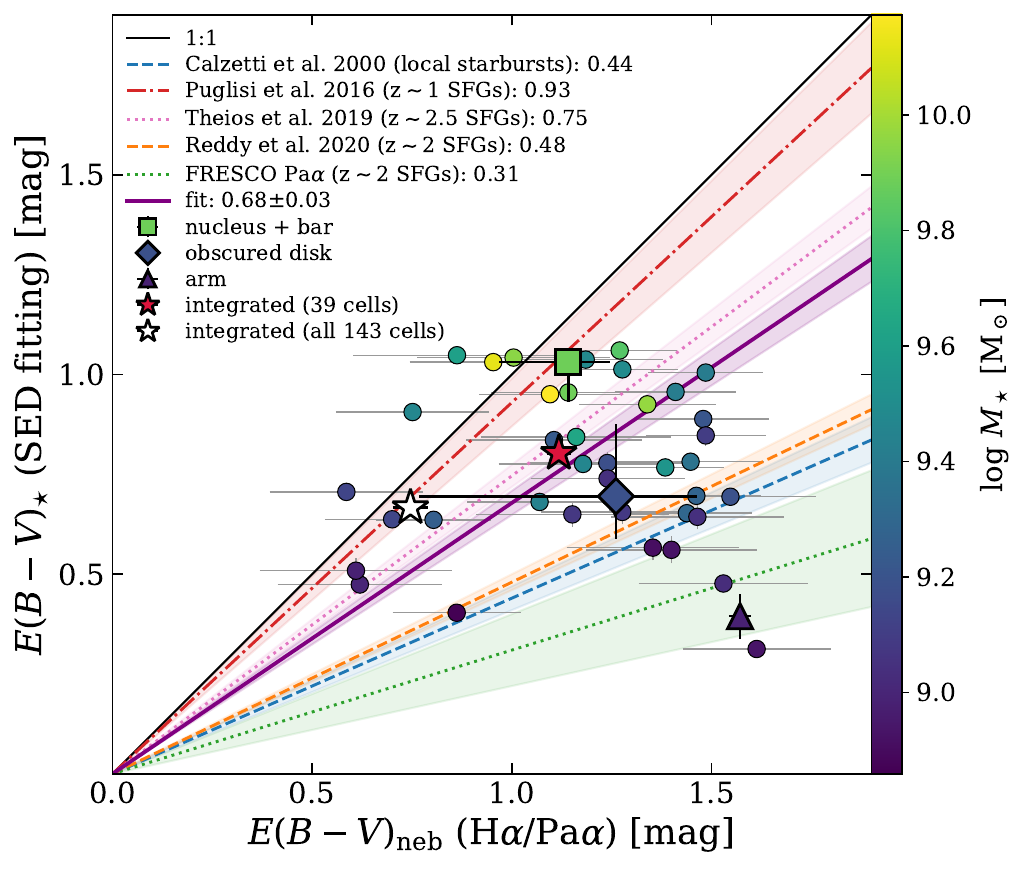}
\caption{Stellar versus nebular color excess in GN20. Each point is one $0.17\arcsec$ MRS cell in which both quantities are constrained (39 cells). $E(B-V)_{\rm neb}$ is derived from the narrow-component H$\alpha$/Pa$\alpha$ ratio with the \citet{Cardelli1989} curve, and $E(B-V)_\star$ is the color excess of the stellar continuum from the effective attenuation of the pixels within the same cell, with the \citet{Calzetti2000} curve. Points are color-coded by the stellar mass of the cell (all cells have the same area, 1.4~kpc$^2$). The large symbols give the median of the cells within the nucleus plus bar (square), the obscured disc (diamond) and the arm (triangle), with the 16--84th percentile range as error bars and the same color scale. The stars show the integrated values, from the co-added line fluxes and the effective stellar attenuation over the same cells: the 39 cells (red) and all 143 cells within the footprint of the pixel fits (white). The solid purple line is the error-weighted fit through the origin with its $1\sigma$ band. The black line is the 1:1 relation found for star-forming galaxies at $z\sim2$ \citep{Erb2006, Reddy2015}. The other lines show published stellar-to-nebular ratios: \citet{Calzetti2000} for local starbursts, \citet{Reddy2020} and \citet{Theios2019} for star-forming galaxies at $z\sim2$--2.5, \citet{Puglisi2016} for star-forming galaxies at $z\sim1$, and the Pa$\alpha$-based value of \citet{FRESCO2026} for the FRESCO galaxies at $z\sim2$, each with its quoted uncertainty as a shaded band.}\label{Fig.EBVstarneb}
\end{figure}

The resulting map is shown in Fig.~\ref{Fig.nebularAV}. Summing the H$\alpha$ and Pa$\alpha$ fluxes over the 39 cells and converting the ratio of the sums into attenuation gives $A_V^{\rm neb}=3.43\pm0.09$\,mag; the cells span 1.8--5.0\,mag with a median of 3.8\,mag. By region, $A_V^{\rm neb}=3.3\pm0.4$\,mag in the nucleus, $3.4\pm0.2$\,mag in the bar and $2.2\pm0.2$\,mag in the obscured disc. Pa$\alpha$ is only marginally detected in the arm ($2.4\sigma$ co-added over its 17 cells), giving $A_V^{\rm neb}=1.4\pm0.7$\,mag, consistent with its low stellar attenuation (Table~\ref{tab:properties}). This is expected despite its bright H$\alpha$, since even without attenuation, the H$\alpha$ flux of the arm predicts a Pa$\alpha$ flux of $8\times10^{-19}$\,erg\,s$^{-1}$\,cm$^{-2}$, equal to the $1\sigma$ noise of the co-added MRS cells. The highest values, 4--5\,mag, lie mostly in the obscured disc around the bar rather than at the peak of the 1.1~mm emission, and over the 39 cells $A_V^{\rm neb}$ does not correlate with the 1.1~mm surface brightness (Spearman $\rho=-0.25$, $p=0.13$). The nebular attenuation therefore does not trace the dust column, as expected if the dust is patchy below our resolution and the lines escape through the least obscured sight lines. The values are lower limits to the attenuation through the full column. Co-adding the lines over all 143 cells within the footprint of the resolved fits gives $A_V^{\rm neb}=2.29\pm0.14$\,mag, lower than the 39-cell value because the 143-cell co-add is dominated by the H$\alpha$-bright, weakly obscured disc, where Pa$\alpha$ is mostly undetected.

Our resolved decrement is complementary to the integrated measurements of \citet{Bik2024}. The Pa$\beta$ flux predicted from our $A_V^{\rm neb}=3.4$\,mag, and the Pa$\alpha$ flux is $\approx6\times10^{-18}$\,erg\,s$^{-1}$\,cm$^{-2}$, below their $3\sigma$ limit, so the non-detection is consistent with our values. The $A_V=17.2\pm0.4$\,mag they derive from the deficit between the Pa$\alpha$ and infrared SFRs is a different quantity, since it is the screen attenuation required to hide the 92\% of the star formation that emits no detectable Pa$\alpha$, dominated by the buried nuclear starburst and AGN, whereas a recombination-line decrement measures only the gas from which both lines emerge. The two values together quantify the geometry. The narrow lines trace the surface layers of the star-forming regions at $A_V\approx3$--5\,mag, while most of the infrared luminosity arises from a volume that no optical or near-infrared decrement can reach.

\subsection{Nebular versus stellar attenuation}\label{sec:neb_vs_stellar}

We compare the resolved nebular attenuation with the stellar-continuum attenuation of the SED fitting. The two are measured on different grids, so for each $0.17\arcsec$ MRS cell we compute the effective stellar attenuation of the $0.06\arcsec$ pixels it contains, $A_V^\star=-2.5\log(\Sigma L_{\rm attenuated}/\Sigma L_{\rm intrinsic})$. We compare color excesses in the convention of \citet{Calzetti2000}: $E(B-V)_\star$ from the \citet{Calzetti2000} curve ($R_V=4.05$) and $E(B-V)_{\rm neb}$ from the \citet{Cardelli1989} curve, and define $f_\star=E(B-V)_\star/E(B-V)_{\rm neb}$. We retain the 39 cells where both measurements are constrained.

Figure~\ref{Fig.EBVstarneb} shows the comparison. The 39 cells span $A_V^{\rm neb}=1.8$--5.0\,mag and $A_V^\star=1.3$--4.3\,mag and lie between the local relation of \citet{Calzetti2000} and the 1:1 line, with 5 of the 39 cells above it. The median per-cell ratio is $f_\star=0.66$ (16--84th percentiles 0.45--0.87) and a fit through the origin gives $f_\star=0.68\pm0.03$. The integrated value over the 39 cells is consistent, $f_\star=0.72$, while co-adding all 143 cells of the footprint gives $f_\star=0.90$, because the integrated lines are weighted towards the H$\alpha$-bright, weakly obscured disc. Restricting the comparison to the 14 cells with Pa$\alpha$ above $3\sigma$, which coincide with the clumps of \citet{Bik2024}, gives $f_\star=0.64$, so the result is not driven by the marginal cells. The ratio increases towards the center: 0.87 in the nucleus and bar (9 cells), 0.60 in the obscured disc (28) and 0.25 in the two marginal arm cells. The cells above unity are those with the highest $E(B-V)_\star$, where the decrement saturates. At $A_V^{\rm neb}\gtrsim4$\,mag the narrow lines escape only from the less obscured surface layers \citep{Calabro2018}, so $E(B-V)_{\rm neb}$ flattens while the stellar value keeps rising.

Galaxy-wide, $f_\star=0.68\pm0.03$ lies between the local starburst value of 0.44 \citep{Calzetti2000} and the $z\sim2$ values of 0.47--0.48 \citep{Reddy2020, Shivaei2020} on one side, and the near-equal reddening ($f_\star\approx1$) of less obscured $z\sim2$ galaxies \citep{Erb2006, Reddy2015} on the other. At $z\sim2$, $f_\star$ decreases from $\approx$1 to the local value as the SFR increases from tens to hundreds of $M_\odot\,{\rm yr}^{-1}$ \citep{Reddy2015}. GN20 lies an order of magnitude beyond that range in SFR, yet its $f_\star$ does not fall below 0.44, consistent with the decrement saturating once the dustiest gas no longer contributes to the lines. Within GN20 $f_\star$ rises from 0.60 in the disc to 0.87 in the nucleus and bar, the values reported for dusty and massive galaxies at $z\sim1$--2 \citep{Kashino2013, Pannella2015, Puglisi2016, Song2026}. Paschen-line measurements at other redshifts support this picture. In local LIRGs, the Paschen lines recover star formation that the Balmer decrement and the optical continuum miss, and the attenuation maps of the gas and of the stars differ in the obscured cores \citep{GimenezArteaga2022}. At $z\sim2$, \citet{FRESCO2026} show that when the dust covers only part of the star-forming regions, the Balmer decrement measures the less reddened ones and underestimates the attenuation, whereas the Paschen lines are less affected. This is the situation in GN20, where $A_V^{\rm neb}$ reaches 4--5\,mag only because Pa$\alpha$ is used. At $z=6.9$, the two dusty galaxies of SPT0311--58 have $A_V^{\rm neb}=2.4$ and 5.8\,mag from Pa$\alpha$/H$\alpha$ \citep{javier23, Arribas2024}, showing that nebular attenuations as high as those measured here in GN20 are already present in dusty galaxies at earlier epochs.

Part of the difference with the local calibration is the choice of lines. \citet{Reddy2026} find that the relation between nebular and stellar reddening is consistent with the Paschen lines being sensitive to heavily reddened OB associations, while the Balmer lines and the ultraviolet continuum are dominated by relatively unreddened ones. Most previous measurements of $f_\star$, including the local calibration of \citet{Calzetti2000}, rest on the Balmer decrement, and the Calzetti ratio was moreover calibrated on local starbursts with much lower color excesses than the GN20 cells, beyond which the Balmer and even the Paschen lines begin to saturate. Our use of Pa$\alpha$ samples deeper into the obscured gas and raises $A_V^{\rm neb}$ relative to a Balmer-based measurement, so a Balmer-based $f_\star$ would be higher, and the central regions are consistent with equal reddening of gas and stars.

Three caveats apply. First, the comparison assumes the \citet{Cardelli1989} curve for the gas and the \citet{Calzetti2000} curve for the stars. From Balmer and Paschen lines, the same range as our decrement, \citet{Reddy2026} derive nebular attenuation curves flatter than the Milky Way one, which they explain by dust that covers only part of the line-emitting gas, while the stellar curves remain steep. A flatter nebular curve gives a larger $A_V^{\rm neb}$ for the same H$\alpha$/Pa$\alpha$ ratio, so if it applies to GN20 our $A_V^{\rm neb}$ is a lower limit and $f_\star$ an upper limit. Second, the comparison includes only two cells in the nucleus, where the broad component, attributed by \citet{Ubler2024} to either the broad-line region or an AGN-driven outflow, dominates the H$\alpha$ flux and the narrow flux is uncertain. Moreover, in heavily obscured cores the escaping line emission originates only from the low-$A_V$ surface layers \citep{Calabro2018}. The dust column through the center of GN20 corresponds to $A_V\approx23$\,mag \citep{Boogaard2026}, of the same order as the $17.2\pm0.4$\,mag that \citet{Bik2024} infer from the Pa$\alpha$-to-infrared SFR deficit. The two tracers average over different timescales, $\sim$10~Myr for Pa$\alpha$ and up to $\sim$100~Myr for the infrared, but in a recent burst such as that of GN20 (${\rm SFR}_{10}/{\rm SFR}_{100}\simeq4.7$, Sect.~\ref{sec:SED_fit_results}) this difference would raise Pa$\alpha$ relative to the infrared, so the deficit reflects obscuration. In addition, and the line emission avoids the brightest dust regions \citep{Boogaard2026}. Our central values of 3--5\,mag are therefore luminosity-weighted attenuations of the least obscured gas and stars along the line of sight, not the extinction of the full column, and stellar masses and SFRs derived from the rest-frame optical and near-infrared are lower limits where such columns dominate. Third, $f_\star$ depends on which stellar population is compared with the gas. The effective color excess of a cell is weighted towards its least obscured stars, while the young population alone, with which the ionized gas is associated, has a color excess higher than the nebular one.

In GN20 the local ratio between the stellar and nebular color excesses of 0.44 underestimates the stellar color excess by 50$\%$ galaxy-wide and by a factor of two in the core and bar. Using a nebular measurement to set the stellar attenuation with f$_\star$ = 0.44 therefore underestimates the obscured stellar mass, and using the stellar attenuation to correct H$\alpha$-based SFRs overestimates them. In galaxies with a similar dust geometry the stellar and nebular attenuations should be measured independently, each with a tracer that reaches the obscured population, such as an energy-balance SED fit with rest-frame near-infrared coverage for the stars and a Paschen-line decrement for the gas. The measured $f_\star$ depends on the fraction of the area that is fully obscured, which may change from source to source, so the GN20 values should not be applied to individual DSFGs without such constraints. The SFR is better derived from the infrared or the Paschen lines than from a corrected H$\alpha$.

\subsection{Resolved star formation efficiency and the molecular gas depletion time}\label{sec:tdep}

\citet{Hodge2015} measured the first resolved star-formation relation in GN20 from the same VLA CO(2--1) map used here \citep{Hodge2013} and the PdBI 880\,$\mu$m continuum as SFR tracer, both at $\approx0.3\arcsec$ resolution and sampled on $0.25\arcsec$ pixels. From 15 independent points at $\Sigma_{\rm H_2}\gtrsim10^{3}$\,M$_\odot$\,pc$^{-2}$, the area where the 880\,$\mu$m continuum is detected, they found GN20 on the sequence of starbursts, with a slope of $N=2.1\pm1.0$. The data assembled here extend this measurement in two ways, both because the SFR of each pixel comes from the energy-balance SED fit of Section~\ref{sec:resolved_SED}, which uses the full rest-frame ultraviolet to millimeter range, including the NOEMA 1.1~mm and PdBI 880~$\mu$m continuum together with the HST and JWST photometry, and not from the dust continuum alone. First, it accounts for both the obscured and the unobscured star formation, independently of the assumed dust temperature. Second, it is available over the whole F770W footprint, including the disc and arm where the 880\,$\mu$m continuum is undetected, so that the relation can be traced over the three structures of Section~\ref{sec:data_prep} and down to 2.5 times lower gas surface densities, all measured from the CO(2--1) map. We therefore combine the resolved SFR map with the CO(2--1) map to derive the star-formation relation at sub-kpc scales in each of the regions identified in Section~\ref{sec:data_prep}, the nucleus, the bar, the obscured disc and the UV-bright arm. We smooth the moment-0 map ($0.19\arcsec$ beam) to the resolution of the SFR map and reproject it onto the $0.06\arcsec$ grid. The CO(2--1) luminosity of each pixel is converted into a molecular gas mass as in \citet{Hodge2015}, with the relations of \citet{Carilli2013} and $\alpha_{\rm CO}=1.1$\,M$_\odot$\,(K\,km\,s$^{-1}$\,pc$^{2}$)$^{-1}$. This conversion factor was derived dynamically for GN20 from the CO(2--1) kinematics themselves \citep{Hodge2013}, assuming thermalized CO(2--1) emission, as we do here. \citet{Boogaard2026} derive a higher $\alpha_{\rm CO}=2.8$ from radiative transfer, but from lower CO fluxes, and their total molecular gas mass, $2.9\times10^{11}$\,M$_\odot$, is the same as ours. They also find that a single conversion factor does not describe the gas profile perfectly; we keep a constant value for comparison with \citet{Hodge2015}. We retain the pixels where CO is detected above $3\sigma$, $\sim$70\% of the fitted area. They hold $M_{\rm H_2}=2.6\times10^{11}$\,M$_\odot$, 89\% of the $2.9\times10^{11}$\,M$_\odot$ on the grid, and 93\% of the resolved SFR. For the fits to the relation the pixels are binned into independent $0.28\arcsec$ cells, one per resolution element.

\begin{figure*}[]
\centering
\includegraphics[width=1\textwidth]{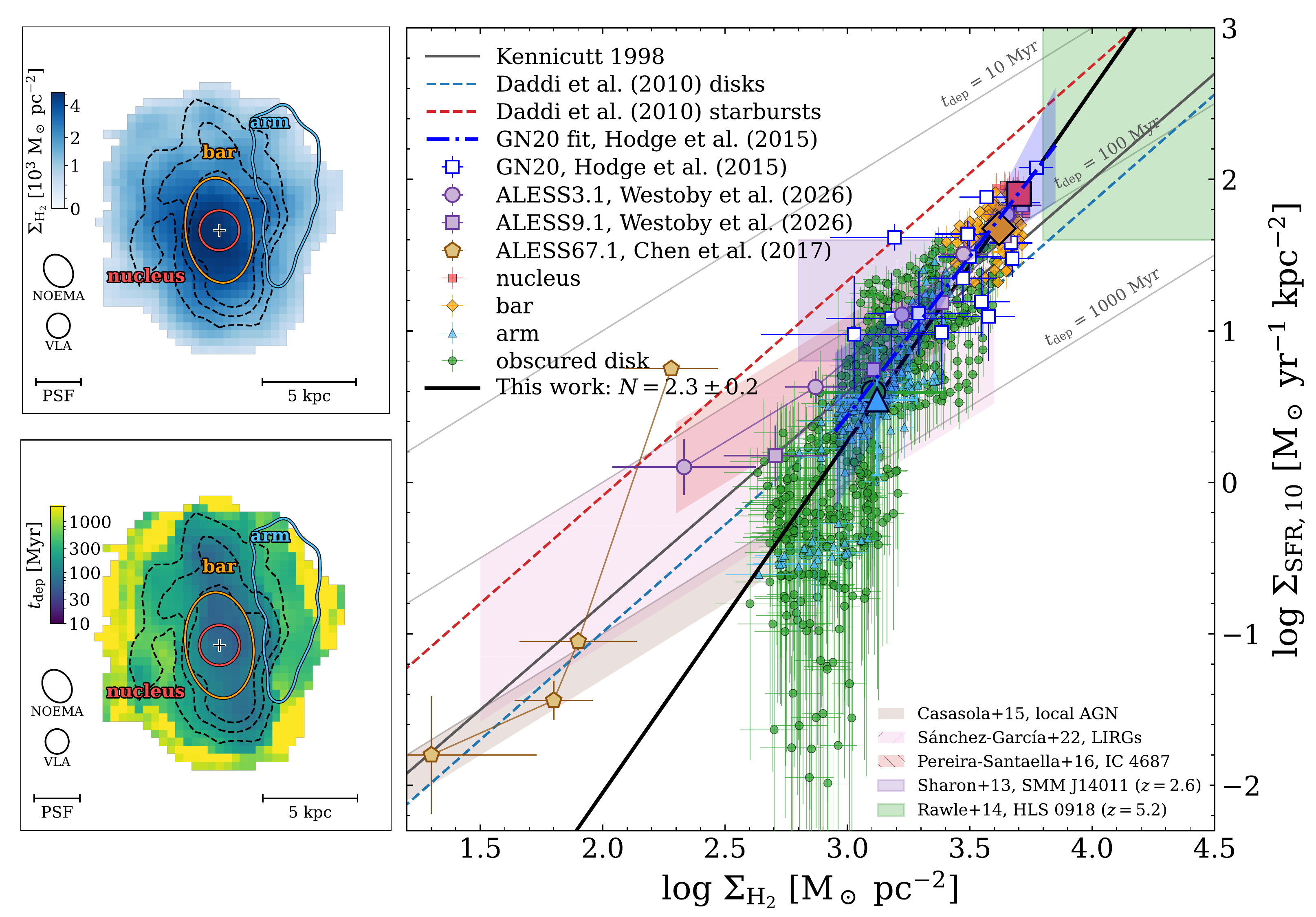}
\caption{Resolved molecular gas and star formation efficiency in GN20. \textit{Left:} molecular gas surface density (top) and depletion time $t_{\rm dep}=\Sigma_{\rm H_2}/\Sigma_{\rm SFR}$ (bottom), for the pixels with CO detected above $3\sigma$ that meet the quality criterion of Sect.~\ref{sec:data_prep}. The regions are outlined as in Fig.~\ref{Fig:GN20_RGB}. Dashed black contours show the NOEMA 1.1\,mm continuum at 7, 15 and 30$\sigma$ \citep{Boogaard2026}. \textit{Right:} the same pixels in the $\Sigma_{\rm SFR}$--$\Sigma_{\rm H_2}$ plane, with 10~Myr SFRs. Large symbols are the region medians with their 16--84th percentile ranges, and the black line is the power-law fit to 30 independent $0.28\arcsec$ cells ($N=2.3\pm0.2$). Open blue squares and the blue dash-dotted line are the measurements and fit of \citet{Hodge2015}. Also shown are ALESS3.1 and ALESS9.1 \citep{Westoby2026}, ALESS67.1 \citep{Chen2017}, the relations of \citet{Kennicutt98} and \citet{Daddi2010}, local AGN hosts \citep{Casasola2015}, local LIRGs \citep{SanchezGarcia2022, PereiraSantaella2016}, and lensed galaxies \citep{Sharon2013, Rawle2014}. Thin grey lines mark depletion times of 10, 100 and 1000\,Myr. The comparison samples adopt $\alpha_{\rm CO}=0.8$--4.35, which shifts them horizontally by up to 0.6\,dex relative to GN20.}
\label{Fig.tdep}
\end{figure*}

The depletion time varies by an order of magnitude across the galaxy and follows the regions of Section~\ref{sec:data_prep} rather than the gas distribution. The resolved median is 330\,Myr. It ranges from 59 and 81\,Myr in the core and bar to 366 and 374\,Myr in the obscured disc and UV-bright arm. The galaxy-wide value, $t_{\rm dep}=M_{\rm H_2}/{\rm SFR}\simeq140$\,Myr, is much shorter. This is because the star formation is concentrated in the center while the gas is spread over the whole galaxy. The core and bar hold 26\% of the molecular gas but 50\% of the SFR. In the $\Sigma_{\rm SFR}$--$\Sigma_{\rm H_2}$ plane (Fig.~\ref{Fig.tdep}, right) the star formation in the core and bar follows the sequence defined by starburst galaxies \citep{Daddi2010}, at $\Sigma_{\rm SFR}\approx50$--$90$\,M$_\odot$\,yr$^{-1}$\,kpc$^{-2}$ and $\Sigma_{\rm H_2}\approx4$--$5\times10^{3}$\,M$_\odot$\,pc$^{-2}$. The obscured disc and arm pixels lie on or below the sequence of normal discs. At the same gas column their efficiency is that of the disc of the local LIRG IC\,4687, resolved at 250~pc with ALMA \citep{PereiraSantaella2016}. A single power law through all regions is correspondingly steep, $N=2.3\pm0.2$ with 0.26\,dex of scatter, consistent with \citet{Hodge2015} and extending their relation 0.4~dex further down in $\Sigma_{\rm H_2}$. The relation is continuous and it connects the disc and arm, at the efficiency of normal discs, to the core and bar, at starburst efficiency, which is reached at $\Sigma_{\rm H_2}\approx2\times10^{3}$\,M$_\odot$\,pc$^{-2}$, the gas surface density at the outer boundary of the bar. On $\sim$100~pc scales in nearby spirals, H\,\textsc{ii} regions follow a relation with slope $\approx$1.85 and form, with high-redshift star-forming clumps and starburst galaxies, a single sequence over three orders of magnitude in gas surface density \citep{Calzetti2026}. GN20 likewise shows a single, continuous relation.
A steepening towards the center is also found at 90\,pc resolution in local LIRGs, with $N\approx0.9$ in the discs and $N=2$--5 inside the central kpc, steepening along the merger sequence \citep{SanchezGarcia2022, sanchezGarcia2026}. At high redshift, the radial annuli of the submillimeter galaxies ALESS3.1 and ALESS9.1 at $z\simeq3.5$ follow slopes of $N=1.4$ and 1.7 with depletion times of $\sim$100~Myr that are shortest in the centers \citep{Westoby2026}, and ALESS67.1 at $z=2.1$ shows the same central concentration \citep[][Fig.~\ref{Fig.tdep}]{Chen2017}. The central annuli of these galaxies lie on the same locus as the core and bar of GN20. The slope of GN20 is steeper because its disc and arm form stars less efficiently at $\Sigma_{\rm H_2}\lesssim10^{3}$\,M$_\odot$\,pc$^{-2}$ than the outer annuli of the ALESS galaxies. Part of this difference may come from the sampling and the SFR tracers. The annuli average over 2~kpc rings, and \citet{Westoby2026} scale the 870~$\mu$m continuum with a single global ratio, which removes radial variations of the dust temperature. \citet{Westoby2026} also show that such kpc-scale relations are reproduced by turbulence-regulated star-formation models \citep{Salim2015} better than by models based on the free-fall time alone \citep{Krumholz2012}.

The bar provides the physical link between the two ends of the relation. Barred potentials drive gas inflow towards the center \citep[e.g.][]{Athanassoula1992}. Such an inflow may be what is seen in the non-circular motions of the H$\alpha$ kinematics of GN20, which are compatible with a radial inflow of 130~km\,s$^{-1}$ \citep[their Appendix~A]{Ubler2024}, although residuals remain in the north-west, where an interaction may also contribute. In GN20 the bar is both a very obscured structure ($A_V\simeq4.5$\,mag, Table~\ref{tab:properties}) and, with the core, the region of shortest depletion time. The cold dust and the CO are concentrated along the same axis (Fig.~\ref{Fig.tdep}), so the short depletion times reflect a strongly enhanced SFR per unit gas rather than a low gas content. At fixed $\Sigma_{\rm H_2}$ the star formation in the bar proceeds at a rate three to five times higher than in the disc, as expected if the bar funnels gas into a compact configuration where the free-fall time is short \citep[e.g.][]{Sheth2005, Hopkins2012}. 

The core, which dominates the dust continuum and hosts the AGN, has, with the bar, the shortest depletion time, but contributes only 16\% of the resolved SFR, so the bulk of the star formation of GN20 takes place in the bar and the obscured disc on timescales of 80--400\,Myr. The arm, the only region where Pa$\alpha$ is only marginally detected, has, with the disc, the lowest $\Sigma_{\rm H_2}$ and the longest $t_{\rm dep}$. Together with its mass-weighted age of $\approx$270\,Myr, this supports its interpretation as a tidally induced structure of comparatively evolved stars rather than a site of intense current star formation. Taken together, these resolved results describe an extended, gas-rich disc forming stars at the efficiency of normal discs, as in local gas-rich LIRG discs such as IC\,4687 \citep{PereiraSantaella2016}, with a bar-driven inflow feeding a compact, obscured starburst and the AGN at the center. Star formation thus proceeds over the full extent of the galaxy, but only the core and bar form stars at a specific rate well above the main sequence, whereas the obscured disc and the arm do so at main-sequence rates.

Using the 100\,Myr SFR instead of the 10\,Myr one, the median depletion times lengthen to 570--590\,Myr in the core and bar, 510\,Myr in the arm and $\approx$1\,Gyr in the disc, the contrast between the regions drops to a factor of two, and the slope flattens to $N=1.5\pm0.2$. The short depletion times of the center are a property of the current burst, younger than 100\,Myr. This does not conflict with \citet{Hodge2015}, since the dust luminosity of a recent burst is powered by its youngest stars. Converted with the standard infrared calibration, the dust luminosity of GN20 corresponds to $\approx1500\,M_\odot\,{\rm yr}^{-1}$, close to the 10~Myr SFR and well above the 100~Myr one. The absolute values scale with $\alpha_{\rm CO}$ and with the CO flux scale (Section~\ref{sec:data}); the ULIRG value of 0.8 would shorten all depletion times by 30\%.

\subsection{GN20 in the context of infrared-luminous galaxies}\label{sec:context}

The resolved analysis gives a consistent picture of GN20. It is a massive, gas-rich galaxy in which a 3~kpc bar may channel gas towards an obscured nucleus that hosts a compact starburst and an AGN. The core and bar hold a third of the stellar mass and half of the current star formation and consume their gas in less than 100~Myr. Their stars are seen through a luminosity-weighted $A_V\simeq4$~mag, but most of their star formation is buried behind columns of 17--23~mag \citep{Bik2024, Boogaard2026}, from which even Pa$\alpha$ does not escape. The surrounding disc forms stars at the efficiency of normal discs behind $A_V\simeq2$~mag. And a young, weakly obscured arm, dominates the rest-frame ultraviolet light while holding a few percent of the mass. The stars that dominate the light, the dust and the gas are therefore not co-spatial. Because the young and old stars of the center are hidden together, the light is dominated by the arm, which hosts only a small fraction of the star formation, so that integrated fits underestimate the stellar mass by a factor of two \citep[obscuration-driven outshining;][]{Li2026, Hamed2026outshining}, and the recombination lines, even Pa$\alpha$, do not reach the buried starburst.

GN20 thus contains, in a single galaxy, the two modes of star formation that integrated studies of the infrared-luminous phase at $z\sim1$--3 distinguish statistically, extended main-sequence star formation in gas-rich discs, and compact starbursts with depletion times of order 100~Myr \citep[e.g.][]{Elbaz2011, Rujopakarn2016}. Which of the two an integrated measurement sees depends on the tracer. Short-timescale and infrared indicators are dominated by the central burst and classify GN20 as a starburst, whereas the 100~Myr SFR and the resolved stellar mass place it on the main sequence. For the population this means that an integrated classification states which component dominates the light rather than how star formation proceeds across the galaxy, and that the stellar-mass and attenuation biases quantified here place obscured galaxies further above the main sequence than their resolved stellar mass does. Both modes can coexist in one object, linked by a bar that feeds the center from the disc.

\section{Conclusions}\label{sec:conclusions}

We have presented a spatially resolved SED analysis of the dusty star-forming galaxy GN20 at $z=4.055$. The study combines PSF-matched HST/ACS, JWST/NIRCam and MIRI imaging, NIRSpec IFU spectrophotometry, and NOEMA and PdBI millimeter continuum at a common resolution of 2~kpc. \texttt{CIGALE} fits have been applied to each $0.06\arcsec$ (0.42~kpc) pixel independently, together with region-integrated fits of the core, the stellar bar and the UV-bright arm. The same grid was applied to the photometry integrated over the pixels, so that the comparison isolates the effect of the spatial decomposition. We also constructed the first spatially resolved H$\alpha$/Pa$\alpha$ decrement in a DSFG at $z>4$, and the resolved Kennicutt--Schmidt relation from the CO(2--1) map at a physical scale of $\sim$400~pc.

Integrated SED fitting underestimates the stellar mass of GN20 by a factor of two. The resolved analysis gives $\log(M_\star/M_\odot)=11.39$, 0.2--0.3~dex above the fits to the integrated photometry. The missed mass is old stellar mass in the obscured regions. It is missed not because young stars outshine old ones throughout the galaxy, but because the obscuration of the center leaves the integrated light to the weakly obscured arm and outer disc, which host a small fraction of the star formation \citep{Li2026}. The difference stays at a factor of two, rather than the factors of 3--10 found in the most extreme cases, thanks to the MIRI imaging covering the rest-frame near-infrared, where the attenuation of the detected stars is low and the old stellar population dominates the light. The same bias acts below our resolution, so the resolved mass is itself a lower limit if stars remain hidden behind the columns implied by the millimeter data.

The multi-wavelength imaging identifies three distinct structures in GN20, defined in Section~\ref{sec:data_prep} and shown in Figures~\ref{Fig:GN20_RGB} and \ref{fig:2D_properties}: the inner core and 2.8~kpc bar, the obscured disc around them, and the UV-bright arm on the western side. The fits give each very different physical properties. The core and the 2.8~kpc bar hold a third of the stellar mass and half of the dust mass in 8\% of the area, are the oldest and most obscured regions ($A_V\simeq4$~mag), and form stars at the highest rate per unit area and per unit mass, 0.7~dex above the $z\sim4$ main sequence. The obscured disc holds half of the mass and of the star formation at the main-sequence rate behind $A_V\simeq2$~mag. The arm is young ($\approx$270~Myr) and the least obscured region ($A_V\simeq1.1$~mag). Averaged over 100~Myr GN20 is a main-sequence galaxy. Its classification as a starburst is set by the current burst in the inner $\sim$3~kpc. The region-integrated masses and ages agree with the independent fits of \citet{Boogaard2026bar}, and the dust mass and luminosity with \citet{Cortzen2020} and \citet{Boogaard2026}.

The H$\alpha$/Pa$\alpha$ decrement gives $A_V^{\rm neb}=3.43\pm0.09$~mag over the regions where both lines are detected with significance, with a wide range of values (1.8--5.0~mag) that do not follow the dust column, as expected for lines that escape through the least obscured sight lines of a patchy medium. By region, it is $3.3\pm0.4$~mag in the core, $3.4\pm0.2$~mag in the bar and $2.2\pm0.2$~mag in the disc. The ratio of stellar to nebular color excess is $f_\star=0.68\pm0.03$ galaxy-wide, in between the local starburst value of 0.44 and the equal reddening of less obscured $z\sim2$ galaxies, and it rises from 0.60 in the disc to 0.87 in the core and bar, where the decrement saturates. In GN20 the local ratio therefore underestimates the stellar attenuation of the core and bar by a factor of two. If the same holds in other dusty galaxies, Balmer-based corrections will miss a comparable share of the obscured stellar mass in their cores.

The distribution of the molecular gas and of the ongoing star formation is such that the gas depletion time, $M_{\rm H_2}/{\rm SFR}$, spans an order of magnitude across the galaxy, with a galaxy-wide value of 140~Myr. The core and bar hold a quarter of the gas but half of the star formation and lie on the starburst sequence of the Kennicutt--Schmidt plane, whereas the disc and arm follow the sequence of normal galaxies. The relation is continuous across the galaxy and steeper than the galaxy-integrated one, with a single slope ($N=2.3\pm0.2$) consistent with \citet{Hodge2015}, and is now traced 0.4~dex further down in gas surface density.

With the resolved stellar mass, GN20 has a baryonic mass of $5.4\times10^{11}\,M_\odot$ consistent with its dynamical mass and a gas fraction of 0.5. The core and bar hold a third of the stellar mass, half of the dust mass and the peak of the CO emission in 8\% of the area, produce half of the current star formation at depletion times below 100~Myr, and host the AGN in the core, whereas the disc and arm form stars at main-sequence rates and the arm is a young structure of only $\approx$300~Myr. The resulting core, with $\log(\Sigma_{M_\star}/M_\odot\,{\rm kpc}^{-2})\simeq9.6$, already has the surface density of the compact quiescent galaxies at $z\sim2$. GN20 is therefore a massive main-sequence disc in which a bar funnels gas into an obscured nuclear starburst, the configuration expected for a galaxy caught in the compaction phase that precedes quenching. GN20 thus offers, in a single galaxy at $z=4$, a resolved view of the processes usually inferred from population statistics: the assembly of a dense core, the role of a bar in feeding it, and the limits of integrated SED fitting and Balmer-line diagnostics in the dustiest systems.

\begin{acknowledgements}
MH and LC acknowledge support from grant PIB2021-127718NB-100, and PGP-G acknowledges support from grant PID2022-139567NB-I00, MH and JAM acknowledge support by grant PID2024-158856NA-I00 funded by Spanish Ministerio de Ciencia e Innovaci\'on MCIN/AEI/10.13039/501100011033, FEDER {\it Una manera de hacer Europa}. This work has made use of the Rainbow Cosmological Surveys Database, which is operated by the Centro de Astrobiología (CAB), CSIC-INTA. We thank B.~Westoby for sharing the resolved star-formation measurements of the comparison sample and for compiling the high-redshift comparison data. H\"U acknowledges support by the Max Planck Society through the Lise Meitner Excellence Program. H\"U acknowledges funding by the European Union (ERC APEX, 101164796). Views and opinions expressed are however those of the authors only and do not necessarily reflect those of the European Union or the European Research Council Executive Agency. Neither the European Union nor the granting authority can be held responsible for them. AJB acknowledges funding from the ``FirstGalaxies'' Advanced Grant from the European Research Council (ERC) under the European Union's Horizon 2020 research and innovation program (Grant agreement No. 789056). IL is supported by the European Research Council (ERC) under the European Union's Horizon 2020 research and innovation programme (DistantDust, Grant agreement No. 101117541). GV acknowledges support from the Italian National Institute for Astrophysics (INAF) under the IAF - Astrophysics Fellowships in Italy grant CUP C59J21034720001 - ``AD MAJORA''. GCJ acknowledges support by the Science and Technology Facilities Council (STFC), by the ERC through Advanced Grant 695671 “QUENCH”, and by the UKRI Frontier Research grant RISEandFALL.
\end{acknowledgements}

\bibliographystyle{aa}
\bibliography{aanda.bib}

\end{document}